\IfFileExists{copernicus.cls}{%
  \documentclass[gmd, manuscript]{copernicus}
}{%
  \documentclass[11pt,a4paper]{article}
  \usepackage[a4paper,margin=2.5cm]{geometry}
  \usepackage{authblk}
  \usepackage{titlesec}
  \usepackage{abstract}
  \usepackage{caption}
}
\graphicspath{{figs/}}

\usepackage[utf8]{inputenc}
\usepackage[T1]{fontenc}
\usepackage{amsmath,amssymb}
\usepackage{graphicx}
\usepackage{booktabs}
\usepackage{longtable}
\usepackage{natbib}
\usepackage{hyperref}
\usepackage{xcolor}

 \newenvironment{featherreading}[1]
  {\par\medskip\noindent\hfill\begin{minipage}{0.85\linewidth}\small
   \hrule\smallskip\noindent\textbf{#1}\par\smallskip\itshape}
  {\par\smallskip\hrule\end{minipage}\hfill\null\medskip\par}

\providecommand{\tophline}{\hline}
\providecommand{\middlehline}{\hline}
\providecommand{\bottomhline}{\hline}
\providecommand{\belowtable}[1]{\par\vspace{2pt}{\footnotesize #1}}
\providecommand{\rr}{\raggedright}

\title{\bfseries Feather v1.0: A light-weight modular framework for reproducible Earth system model evaluation and traceable AI-assisted interpretation applied to the EERIE ensemble}

\author[1]{Armelle Reca Remedio\thanks{Correspondence to: Armelle Remedio
  (armelle.remedio@awi.de)}}
\author[1]{Dmitrii Pantiukhin}
\author[1]{Ivan Kuznetsov}  
\author[1]{Maqsood Mubarak Rajput}
\author[1]{Sebastian Beyer}
\author[1]{Suvarchal Kumar Cheedela}
\author[1]{Rohit Ghosh}
\author[1,2]{Thomas Jung}
\author[1]{Nikolay Koldunov}

\affil[1]{Alfred Wegener Institute, Helmholtz Center for Polar and Marine
  Research (AWI), Bremerhaven, Germany}
\affil[2]{Institute of Environmental Physics (IUP), University of Bremen,
  Bremen, Germany}
\runningauthor{Remedio et al.}
\runningtitle{Feather tool}

\begin{document}
\nolinenumbers % arXiv does not allow line numbers
\maketitle

\begin{abstract}
The increasing volume and complexity of high-resolution Earth system model simulations pose challenges for systematic model evaluation. Existing diagnostic frameworks automate data processing, statistical analysis and visualization, but interpreting the large number of resulting figures remains largely manual. This step limits the scalability of multi-model, multi-member ensemble evaluation and motivates approaches that combine automated diagnostics with AI-assisted interpretation while maintaining scientific reproducibility and traceability.

We introduce \texttt{Feather v1.0}, hereafter referred as Feather, a Python framework that integrates modular diagnostics, ensemble analysis, provenance tracking and AI-assisted interpretation within a common workflow. 
The diagnostic suite of Feather covers atmospheric and oceanic mean states including sea ice. 
Simulations are compared with observational references and with an option to compare with CMIP6 and HighResMIP benchmark ensembles.
Each diagnostic figure created is accompanied by a machine-readable record. 
These records together with the figures are used by Large Language Models (LLMs) to produce numerical statements that identify spatial patterns, compare simulations and generate structured scientific descriptions. 
These statements are then used to verify the diagnostic results along with provenance and verification tools to identify inconsistencies in input data, processing and interpretation outputs. 

We demonstrate Feather using the ten-member EERIE ensemble, which is composed of four high-resolution ocean-atmosphere coupled models evaluated over the historical period (1980–2014). 
Using the Feather framework, we performed several diagnostics and estimated the intermodel and intramodel spread based on different observational datasets and CMIP6 benchmark. We produced 681 structured figure descriptions and about 60 \% had recorded summary statistics in the interpretation workflow. Most of the numerical statements explicitly attributed to these statistics agreed with the stored values within 2 \%. All descriptions remain traceable to their figures and records through stored fingerprints, while their spatial and physical interpretations require expert review. The figures, their records and the descriptions are presented together in a static dashboard, organised by diagnostic. From the descriptions, the report stage selected 13 figures under seven scientific themes and drafted a LaTeX report of about 8,400 words, which compiled to PDF without manual intervention.
Applications to sea-surface-height variability and Köppen–Trewartha climate classification further demonstrate the integration of new analyses into the framework.

Overall, Feather provides scientists with a streamlined workflow for evaluating large and heterogeneous model ensembles, from data access and diagnostic computation to interpretation, visualization and reporting. Its modular design reduces the effort required to add new analysis, while automated figure descriptions and reports help scientists identify results that warrant further investigation. By bringing these steps together in a configurable and reproducible framework, Feather is a useful tool that reduces repetitive processing and manual inspection, allowing researchers to focus on the scientific interpretation of model performance.

\end{abstract}

\section{Introduction}

Advances in computational capabilities are enabling Earth system models (ESMs) with increasingly high spatial resolution and more complex representations of climate processes. At the same time, coordinated model intercomparison projects, such as the Coupled Model Intercomparison Project Phase 6  (CMIP6; \citealp{eyring_overview_2016}) and the emerging CMIP7 \citep{dunne_evolving_2024}, bring together simulations from multiple modelling centers to assess model performance, systematic biases and climate variability. The growing number of dynamical and statistical models, ensemble members and simulated variables creates a need for systematic, consistent and reproducible evaluation.

The volume of high-resolution output adds to this challenge. A single 30-year simulation at 5 km resolution can generate approximately 1 PB of data, while the estimated output for a complete HighResMIP2 Tier-1 protocol from one such model approaches 11 PB, exceeding the entire CMIP5 archive \citep{nurisso2026aqua}. These demands have motivated the development of diagnostic frameworks that automate data access, processing and model evaluation. AQUA provides modular and efficient analysis of heterogeneous high-resolution climate datasets \citep{nurisso2026aqua}, while ESMValTool offers standardized preprocessing, quantitative metrics and multi-model benchmarking \citep{righi2020esmvaltool,lauer2025esmvaltool}. More recently, the CMIP7 Rapid Evaluation Framework (REF, \citealp{hoffman_rapid_2026}) has integrated existing community diagnostic tools to provide automated model benchmarking and rapid feedback as simulations become available.

Current diagnostic frameworks have substantially improved the efficiency and consistency of computation but most still lack the interpretation layer, and the step from a figure to a statement about what it shows is left entirely to the scientist. Quantitative metrics can identify biases and differences in model performance, but understanding their spatial patterns, relationships across variables and consistency among ensemble members requires further scientific interpretation.
At the data volumes of current high-resolution, multi-member ensembles, a single evaluation produces hundreds to thousands of figures, and it is this interpretation, rather than the computation of the diagnostics, that has become the main bottleneck in model evaluation.

The results of a model evaluation depend not only on the simulations and the
reference data, but also on a chain of processing decisions: which files and
time steps were read, how units and sign conventions were converted, how
fields were remapped to a common grid, and which benchmark models were
included or excluded. Each of these decisions can change the reported biases,
and many of them are made automatically by the software, without being visible
in the final figure. As evaluations grow to include several high-resolution
configurations, multiple ensemble members and large benchmark ensembles, the
number of such decisions increases, and the results become difficult to
reproduce or to check without a record of how they were produced. Provenance,
the documented history of a result from its inputs through the processing
steps and software to the final output \citep{moreau2013prov}, provides such
a record. ESMValTool already records provenance for its outputs
\citep{righi2020esmvaltool}, in line with minimum standards for publishing
computational results \citep{irving2016} and with the FAIR principles
\citep{wilkinson2016}. Provenance becomes even more important when figures
are interpreted automatically, because a generated description is only
meaningful as long as it can be traced to the figure and the numbers it
describes.

Vision--language models (VLMs) offer opportunities to support this task. VLMs combine visual and textual information to interpret images and generate natural-language descriptions \citep{li2023blip2,liu2023visual}. 
Recent large language models (LLMs) such as Gemini 2.5 \citep{gemini2025} and GPT-5.2 \citep{openai2025gpt52} are natively multimodal and accept images as well as text as input, so that these capabilities are increasingly provided by general-purpose LLMs.
Some of these models also carry substantial knowledge of climate science 
such as LLM-based systems combined with climate model output that already provide localized, context-aware climate information \citep{koldunov2024local, kuznetsov2025climsight},
and grounded in assessment reports that answer questions on climate science \citep{vaghefi2023chatclimate}. 
In climate model evaluation, such models can therefore potentially identify spatial patterns, compare model behavior and summarize results across diagnostic figures.

Domain knowledge alone does not make such interpretations reliable. A diagnostic figure passed to a model without its context yields a fluent description, but the reading of realistic scientific charts by multimodal LLMs remains well below human performance \citep{wang2024charxiv}, and the description may misrepresent numerical values or overlook which variable, observational reference, period and processing steps the figure represents. Studies of AI systems applied to Earth system data without structured context and validated tools have shown that these systems are prone to silent errors, that is, plausible figures and statistics that are scientifically incorrect and are delivered without any indication of failure \citep{zhou2026silent,kuznetsov2026aware,nguyen2026terrabench}. Pairing each figure with its provenance, its processing details and the statistics computed from the data is therefore a precondition for reliable AI-assisted interpretation. 

Feather, the Python framework introduced here, is designed to reduce the aforementioned bottleneck: it combines diagnostic computation, structured metadata, provenance tracking and AI-assisted interpretation within a common workflow.
Each diagnostic figure is accompanied by a machine-readable record (Sect 2.3). Feather provides both the figure and its record to an LLM, allowing spatial patterns to be interpreted using numerical information calculated by the diagnostics rather than estimated from the image. Generated readings are linked to their source figures and metadata, while provenance and verification tools help identify inconsistencies in input data, processing and saved readings.

Feather supports both intermodel and intramodel comparisons in multi-model, multi-member ensembles. 
Intermodel comparisons examine differences across model configurations, whereas intramodel comparisons assess the spread among ensemble members of the same model configuration. This distinction follows established approaches to multi-model and initial-condition ensemble analysis \citep{deser_insights_2020, maher_more_2021} and allows systematic differences between configurations to be examined alongside member-to-member variability. In addition, modularity is a central feature of Feather. New analysis can be added through a common diagnostic interface. This feature reduces the implementation effort and allows scientists to apply additional diagnostics without modifying the underlying workflow.

We demonstrate Feather using the ten-member ensemble from the European Eddy-Rich Earth System Models (EERIE) project, which investigates the role of ocean mesoscale processes in climate variability and change \citep{ghosh_eerie_inprep}. The application includes four high-resolution coupled model configurations evaluated over 1980–2014 against observational references and CMIP6 benchmarks. It demonstrates the capability of Feather to process heterogeneous model archives, compare individual members and model configurations, and generate structured readings across a broad diagnostic collection. We also assess the consistency of the generated descriptions and illustrate the addition of new diagnostics using sea-surface-height variability and the Köppen climate classification modified by Trewartha \citep{trewartha1980introduction}.

Feather builds on established diagnostic approaches by connecting scientific calculations with AI-assisted interpretation and the information needed to trace and check the results. 
Its aim is to reduce the repetitive processing of figures, so that researchers can focus on understanding model behavior. It is not intended to replace quantitative diagnostics or scientific judgment.
By integrating data access, diagnostics, interpretation, visualization and reporting, Feather provides a configurable and reproducible workflow for evaluating increasingly complex Earth system model ensembles.

Section 2 describes the framework design, implementation, and the interpretation layer. Section 3 introduces the EERIE ensemble and its data sources followed by the application results (Sect. 4), evaluation of AI-assisted readings (Sect. 5) and its limitations (Sect. 6). Section 7 summarizes the conclusions.

\section{Data and methods}
\label{sec:data_methods}

\begin{figure}[t]
\centering
\includegraphics[width=\textwidth]{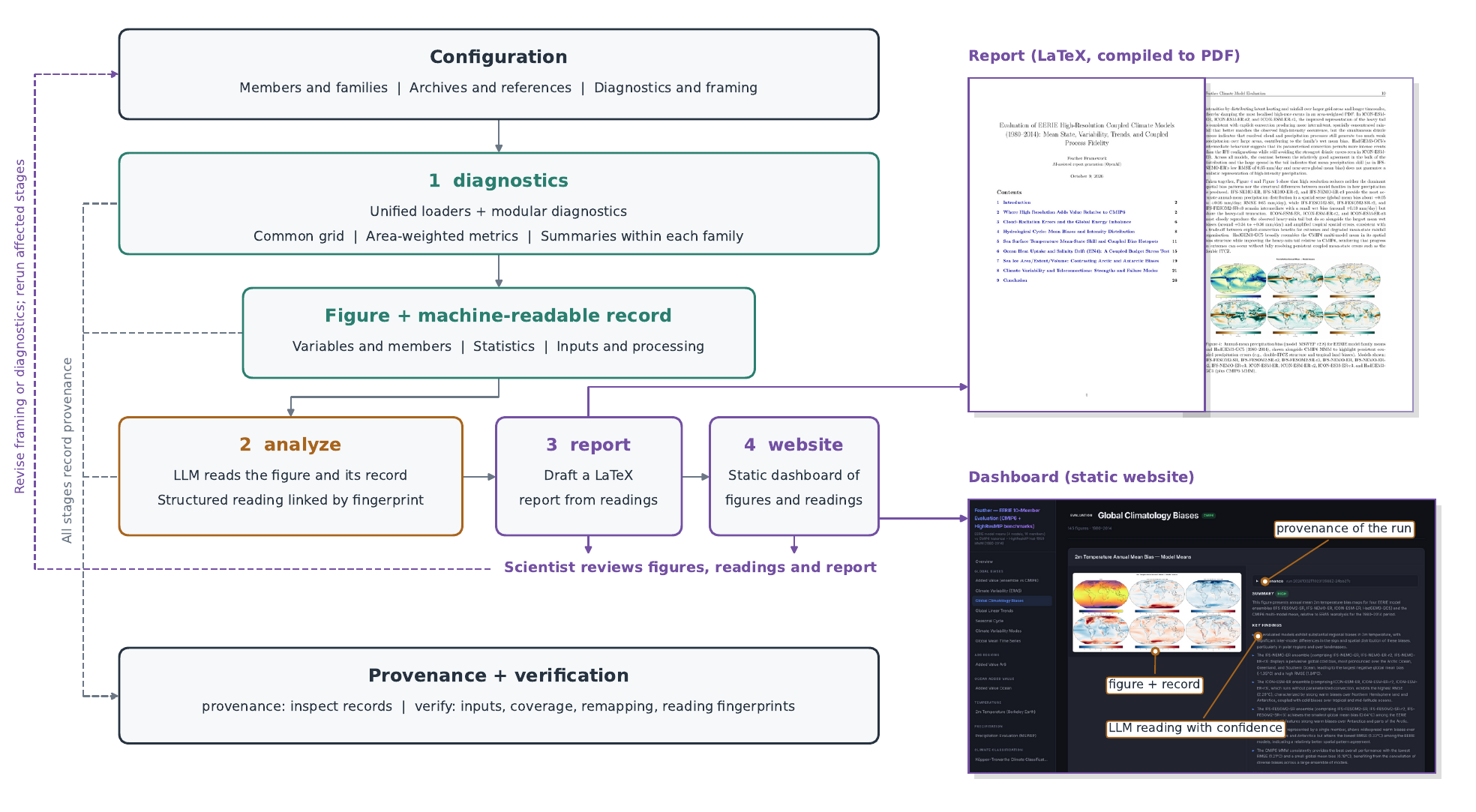}
\caption{The Feather workflow for multi-model, multi-member evaluation. A shared configuration specifies simulations, data sources, reference datasets, and diagnostics. Common data readers and modular diagnostics produce figures paired with machine-readable records of the scientific context, statistics and provenance. A multimodal large language model (LLM; Gemini 2.5 Flash) takes both images and text as input and generates a structured reading of each figure, linked to both by fingerprints. A second, text-only LLM (GPT-5.2) uses the readings to draft a LaTeX report, and the readings are presented with the figures in a static dashboard. The snapshots show the title page and one page of the report for the EERIE ten-member evaluation, and the dashboard page of the annual near-surface temperature bias with its provenance panel and reading. Provenance and verification commands check the links between data, processing, figures and readings. Individual stages can be rerun as needed.}
\label{fig:workflow}
\end{figure}

Feather is a tool developed in python for diagnostic evaluation of multi-model, multi-member Earth system simulations. Its workflow consists of four stages: \texttt{diagnostics}; \texttt{analyze}; \texttt{report}; and \texttt{website} that can be executed together or independently (Fig.~\ref{fig:workflow}). The first stage computes diagnostics and saves figures with machine-readable records; the other stages generate structured AI-assisted descriptions, draft a LaTeX report, and build a static dashboard. 
Because each stage writes its
results to files before the next one starts, the researcher can inspect them
at any point, revise the configuration, the comparison framing or the
selection of diagnostics, and rerun only the affected stage; the drafted
report remains an editable LaTeX document. 
Scientific review by the researcher is an integral part of the Feather
workflow: the figures, records and readings are designed to be inspected
before conclusions are drawn, and the results of this review feed back into
the configuration, the selection of diagnostics and the framing of the
interpretation.
Two subcommands of the \texttt{feather} command-line tool inspect completed outputs: \texttt{feather provenance} displays the provenance record of a figure or of a run, and \texttt{feather verify} checks the outputs against that record. 

\subsection{Configuration and data access}
\label{sec:backends}

One YAML file specifies the simulations and data locations, observational references, benchmark ensembles, analysis periods, regridding options, and language models. It also defines the purpose of the evaluation through \texttt{comparison\_type} (\texttt{multi\_model}, \texttt{resolution\_sensitivity}, \texttt{single\_model}, or \texttt{baseline\_evaluation}) and \texttt{comparison\_description}; these settings inform the reading prompts (Sect.~\ref{sec:interpretation}).

Feather distinguishes intermodel and intramodel comparisons through assigning each simulation using the \texttt{family} setting. The \texttt{ensemble\_mode} parameter selects either \texttt{pooled} statistics across configured simulations or \texttt{per\_family} summaries calculated separately for each model configuration. The EERIE application uses the latter to retain differences between model configurations with unequal numbers of members (Sect.~\ref{sec:eerie_application}).

Feather provides one data reader for each archive format: CMOR, CMIP and CORDEX directory structures, Intake catalogues, HEALPix data in Zarr or NetCDF, GRIB files, and Kerchunk reference stores. All readers return data through the same interface, and Feather chooses the reader for each simulation from the configuration. A diagnostic therefore requests a variable without needing to know where or how it is stored, and members held in different archives can be evaluated together without changing the scientific calculations. Shared grid-handling functions let the same diagnostic run on regular latitude--longitude and HEALPix grids. Section~\ref{sec:eerie_data} shows why this is needed for EERIE, where the members of one ensemble are distributed across several archive formats.

\subsection{Modular diagnostics, regridding and statistics}
\label{sec:registries}
\label{sec:regridding}
\label{sec:statistics}

Diagnostics are registered through a common interface. 
Each diagnostic is implemented as a subclass of an abstract base class (\texttt{DiagnosticBase}), which declares its variables, domain and dashboard group and requires two methods: \texttt{compute}, which returns the results, and \texttt{plot}, which returns the figures together with their metadata. A class decorator registers each diagnostic by name, so that it can be selected in the configuration or on the command line. The base class provides the shared functions for data loading, regridding, area weighting and the writing of figure records, which are therefore not reimplemented in each diagnostic.
The diagnostic suite covers atmospheric and ocean conditions, sea ice, teleconnections, and climate classification. Two examples of adding diagnostics are presented in Sect.~\ref{sec:extending}.

Feather uses the \texttt{nereus} library \citep{koldunov2026nereus} to regrid model, reference observational dataset, and benchmark fields to a desired common latitude--longitude grid. State variables use bilinear interpolation; precipitation and other flux-like fields use area-conservative remapping to better preserve spatial integrals. In a test coarsening a precipitation-like field from $0.5^{\circ}$ to $2^{\circ}$, the integral error was $+0.004\%$ with conservative remapping, compared with $-0.487\%$ to $+0.649\%$ for the tested point-based methods. These values illustrate method sensitivity, not general error bounds.

Constructing conservative weights is computationally demanding: for a $0.25^{\circ}$ target grid, the 6.48-million-point MSWEP source required about 51\,min and 13.6~GB of peak memory in a single-core test. 
Once built, the weights are cached and applied in 0.18\,s per field for the
MSWEP grid, compared with about 51\,min for their construction.
A configurable limit on the combined number of source and target points
triggers a fallback to point interpolation when the construction would be too
expensive. Point interpolation does not conserve area integrals: when a flux
or precipitation field is coarsened, it samples individual source values
instead of averaging them, which biases area means and overstates local
extremes. Any fallback is therefore recorded in the provenance. The EERIE
configuration raises the limit to 8 million points, and all 385 remapping
steps of flux variables in the evaluation used conservative weights.

Bias-map diagnostics record area-weighted mean bias and root-mean-square error (RMSE), with additional statistics as appropriate to the diagnostic. Where implemented, a paired spatial $t$-test evaluates mean model--reference bias using cell-area weights and Kish's effective sample size \citep{kish1965survey}, while a variance ratio compares spatial variability:
\begin{equation}
F = \frac{\operatorname{Var}_{w}(\mathrm{model})}{\operatorname{Var}_{w}(\mathrm{reference})}.
\label{eq:variance_ratio}
\end{equation}
The associated $p$-values are nominal: unequal-area weighting does not account for spatial dependence, so these tests are descriptive aids rather than standalone evidence of scientific significance.

\subsection{AI-assisted interpretation and reporting}
\label{sec:figure_records}
\label{sec:interpretation}

\begin{figure}[t]
\centering
\includegraphics[width=0.96\textwidth]{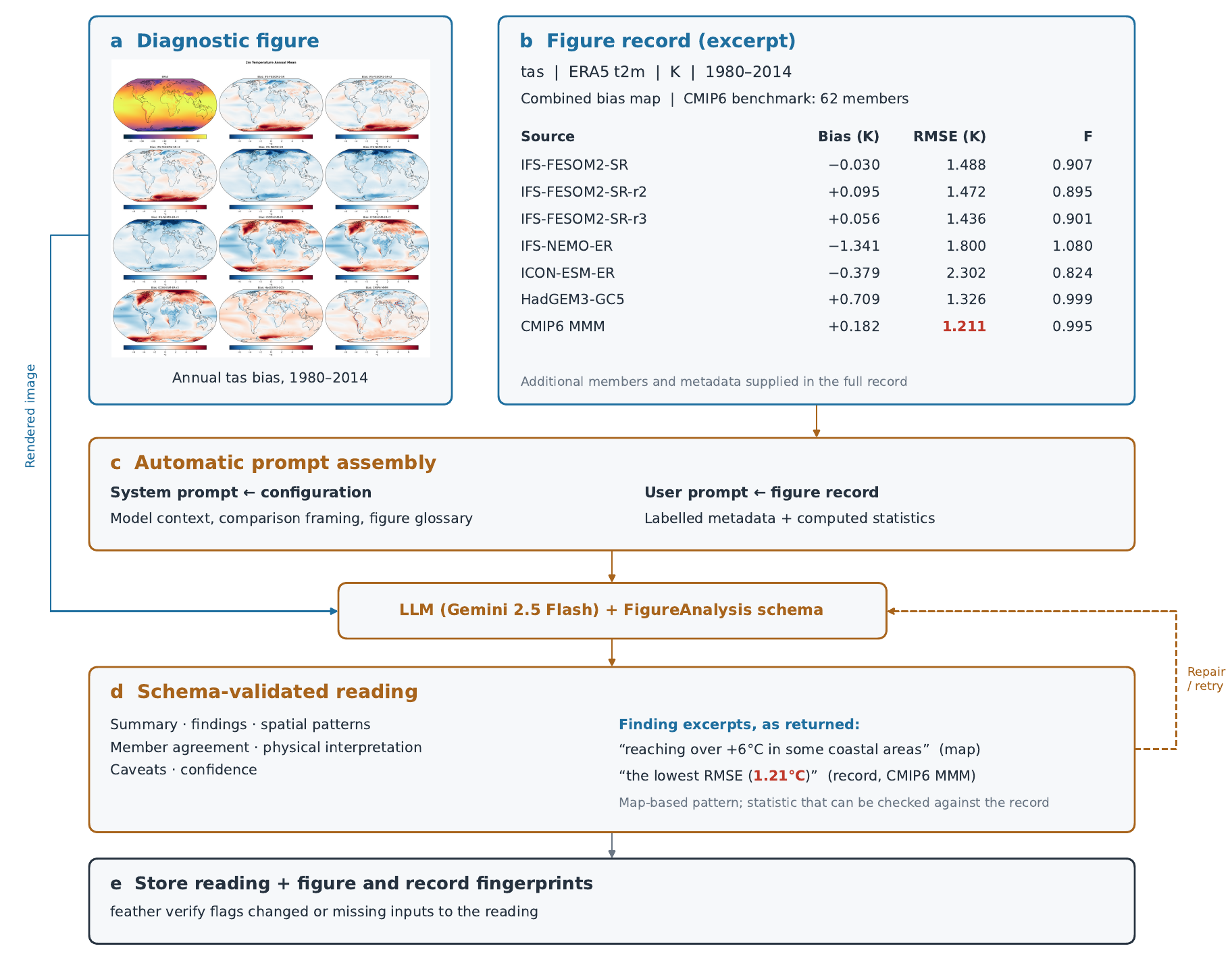}
\caption{AI-assisted interpretation in Feather, illustrated for the annual near-surface air temperature bias. (a) Diagnostic figure. (b) Excerpt of its machine-readable record with computed statistics. (c) Automatic prompt assembly from the configuration and the record. (d) Structured reading returned by the LLM and validated against the schema; the two excerpts show one finding read from the map and one that can be checked against the record. (e) Stored reading with the fingerprints of the figure and the record. Responses that fail validation are repaired or retried (dashed arrow).}
\label{fig:llmlayer}
\end{figure}

Each diagnostic figure is paired with a machine-readable JSON record, which is written when the figure is generated. The record lists the evaluated variables and simulations, reference products, benchmark members, time period, plot type, computed statistics and processing steps. Its numerical values come directly from the diagnostic calculations and are not inferred from the image. The figure and its record together form the input to AI-assisted interpretation (Fig.~\ref{fig:llmlayer}).

Supplying this record with the image is the central design choice of the interpretation layer, and it addresses the limitation identified in the Introduction: a model that sees only the image must estimate values from color scales and knows nothing of the reference, the members or the processing behind the figure. In Feather, the LLM computes no statistics; it interprets numbers produced by validated diagnostics. This design follows two findings. LLMs that write their own analysis code often fail silently, producing plausible but wrong figures and statistics, whereas LLMs that compose workflows from validated tools fail far less often \citep{zhou2026silent}. Data curated for human experts can also mislead automated agents, which lack the implicit knowledge those experts bring \citep{kuznetsov2026aware}. Providing the computed statistics and processing context limits the scope for such errors and makes each statement checkable against the record (Sect.~\ref{sec:audit}).

The \texttt{analyze} stage assembles two prompts automatically. The system prompt is built from the configuration and carries the model context, the comparison framing given by \texttt{comparison\_type} and \texttt{comparison\_description}, and a figure glossary. The user prompt is built from the figure record and carries its metadata and computed statistics, which are then sent to the LLM. The LLM describes the spatial patterns visible in the figure and can refer to the computed statistics when comparing models and ensemble members. Prompts require each evaluated model configuration to be discussed by name, whereas benchmark ensembles may be summarized collectively. 

The interpretation of one figure, hereafter a \emph{reading}, is requested in a fixed JSON structure with seven fields: a summary, key findings, spatial patterns, model agreement, physical interpretation, caveats, and a self-assessed confidence level. Each response is validated against this structure. Truncated or malformed responses are repaired where possible and the request is otherwise retried, and any repair is recorded with the reading. Validation establishes that the expected fields are present. 

Each accepted reading stores SHA-256 digests of the figure, of the record and
of both prompts, together with the identifier of the LLM. The digest of the
record excludes fields that change on every save (time stamp, run identifier
and provenance), so that it changes only when the content of the record
changes.
A reading can therefore be traced to the inputs from which it was generated, and it can be reused or regenerated without repeating the diagnostic calculations. The \texttt{report} stage combines the records, the readings, and per-diagnostic summaries to draft a \LaTeX{} report, while \texttt{website} presents figures and readings in a static dashboard. Both outputs support scientific inspection and communication; publication-ready conclusions remain the responsibility of the researchers. The consistency of the readings with the recorded statistics is examined in Sect.~\ref{sec:audit}.

\subsection{Provenance and verification}
\label{sec:provenance}

Feather records how diagnostic results were produced at three connected levels. A run record identifies the code revision, configuration, software environment, and execution settings. Diagnostic records capture the input files, their actual temporal coverage, the benchmark selection, and the regridding decisions. Each figure record links the corresponding output to its run and to the relevant processing events. This information is captured at the points where data and processing choices are made and does not alter the scientific data arrays.

Input fingerprints contain the file path, size, and modification time by default. Content hashes provide a stronger check where practical, and the policy can be set separately for model and observational inputs. Records can also be exported as W3C PROV-JSON. 
Provenance capture runs alongside the scientific calculations and is designed
never to stop them: if a capture step fails (for example, when a run is
interrupted, when the code revision or an input fingerprint cannot be
determined, or when a processing step is not instrumented), an error is
recorded or the entry is missing, and the run continues. A successful run
therefore does not guarantee a complete record, and \texttt{feather verify}
reports figures with missing or incomplete provenance.

Numerical statements were extracted from all text fields of each reading with a regular expression that identifies a named statistic (global mean bias, root-mean-square error or variance ratio) followed within the same clause by “of” and a number. 
For this study, the numerical consistency of the readings was assessed after
the evaluation with a separate script.
A statement was counted as matching when the quoted number agreed within 2\% (relative) with any numerical value of the summary statistics in the corresponding figure record, excluding p-values. The check therefore establishes that a quoted value exists in the record, but not that it is attributed to the correct model, statistic or unit. Readings whose records contain no summary statistics were excluded.

\section{Application to the EERIE ten-member ensemble}
\label{sec:eerie_application}

The Feather workflow is demonstrated using ten simulations from four high-resolution coupled model configurations of the EU European Eddy-Rich Earth System Models (EERIE) project. The application covers data access across different archives, observational benchmarking, intermodel and intramodel comparisons, and AI-assisted interpretation.

\subsection{Model configurations and data coverage}
\label{sec:eerie_models}
\label{sec:eerie_data}

The four models used are listed in Table \ref{tab:models}.
The ensemble comprises three realizations each of 
IFS-FESOM-ER  \citep{ghosh_century-long_2026}, 
IFS-NEMO-ER \citep{ortega2026ifsnemo} and 
ICON-ESM-ER \citep{hohenegger2023sapphire, jungclaus2022icon,korn2022icono}, and one realization of 
HadGEM3-GC5E-HH \citep{roberts_hierarchy_inprep, xavier2026gc5}.
Atmospheric grid spacing is approximately 9--20~km and ocean spacing approximately 5--13~km, depending on the configuration and latitude \citep{eerie_models}. Model and observational fields are generally evaluated on a common $0.25^{\circ}$ latitude--longitude grid. 
In this paper, IFS-FESOM-ER and HadGEM3-GC5E-HH carry also the identifier IFS-FESOM2-SR and HadGEM3-GC5, respectively, in the figure labels, records and dashboard as written in their data archive.
Table~\ref{tab:models} summarizes the model components and data access. 

\begin{table*}[t]
\centering
\footnotesize
\caption{Configurations, ensemble members, coupled components and archive
access in the EERIE evaluation. The archive identifier is the name used in the
EERIE archive and therefore in the figure labels, figure records and dashboard;
the configuration name is used in the text. r1--r3 denote three realizations
of the same configuration. Horizontal grid spacings are nominal; the number of
vertical levels is given in parentheses.}
\label{tab:models}
\begin{tabular}{@{}p{0.105\textwidth}p{0.15\textwidth}p{0.075\textwidth}%
p{0.17\textwidth}p{0.19\textwidth}p{0.12\textwidth}p{0.10\textwidth}@{}}
\toprule
Configuration & Archive identifier, members & Centre & Atmosphere & Ocean & Sea ice & Archive access \\
\midrule
IFS-FESOM-ER & IFS-FESOM2-SR, r1--r3 & AWI &
  IFS CY48R1, Tco1279 ($\sim$9\,km; 137) &
  FESOM 2.5, unstructured NG5 (5--13\,km; 70) &
  FESIM & CMOR; Kerchunk \\
IFS-NEMO-ER & IFS-NEMO-ER, r1--r3 & BSC &
  IFS CY48R1, Tco1279 ($\sim$9\,km; 137) &
  NEMO 4.0.7, eORCA12 ($\sim$8\,km; 75) &
  SI3 & CMOR \\
ICON-ESM-ER & ICON-ESM-ER, r1--r3 & MPI-M &
  ICON-A, R2B8 ($\sim$10\,km; 90) &
  ICON-O 2.6.6, R2B9 ($\sim$5\,km; 72) &
  FESIM/MPI-OM & CMOR; Kerchunk \\
HadGEM3-GC5E-HH & HadGEM3-GC5, r1 & MOHC &
  UM GAL9, N640 ($\sim$20\,km; 85) &
  NEMO 4.0.4 (GOSI9), eORCA12 ($\sim$8\,km; 75) &
  SI3 & Dedicated NetCDF \\
\bottomrule
\end{tabular}
\end{table*}

For the three eddy-rich coupled configurations (IFS-FESOM2-SR, IFS-NEMO-ER and ICON-ESM-ER), the first historical member starts in 1950 after a coupled spin-up under constant 1950 forcing. The second and third members branch from the first in 1975 with a perturbed ocean state, so their shared history should be kept in mind when interpreting member-to-member spread. HadGEM3-GC5E-HH instead follows the CMIP6 protocol, starting in 1850. The EERIE models were developed for centennial integrations with limited scope for systematic coupled tuning, which is relevant when interpreting their mean-state biases. All simulations cover the 1980–2014 evaluation period.

The EERIE simulations were initially available in varying format. The first
member of each configuration is published as CMOR-standardized NetCDF on a
common 0.25$^{\circ}$ grid, whereas the r2 and r3 members of IFS-FESOM-ER and
ICON-ESM-ER were available only as Kerchunk reference stores with
model-specific variable names, sign conventions and fill values. New simulations such as the r2 and
r3 members of IFS-NEMO-ER are held in a separate archive, and HadGEM3-GC5E-HH
is provided as dedicated NetCDF files with its own grid label. Feather reads
all of these through its common data-loading interface
(Sect.~\ref{sec:backends}), which converts names, units and sign
conventions so that the diagnostics receive identical inputs. Availability
also differs between members: ICON-ESM-ER r2 and r3 have no three-dimensional
ocean or atmosphere fields, so the subsurface ocean and stratospheric
diagnostics are computed without them, and their ocean and sea-ice output
lacks 5 months (r2) and 17 months (r3). Climatologies are computed from the
available months, whereas time series show the gaps. These data issues are
recorded in the provenance.

\subsection{Observational references and benchmark ensembles}
\label{sec:eerie_references}

The Feather diagnostics evaluated in the EERIE application, with their variables, reference datasets,
products and recorded statistics, are listed in
Tables~\ref{tab:diagnostics} and~\ref{tab:diagnostics2}
(Appendix~\ref{app:diagnostics}).
Atmospheric fields are compared mainly with ERA5 \citep{hersbach2020}, radiative fluxes with CERES EBAF \citep{loeb2018}, whose surface components differ appreciably among CMIP6 models \citep{wild_global_2020}, ocean temperature and salinity with EN4 v4.2.2 \citep{good2013en4}, sea-surface temperature with ESA-CCI \citep{merchant2019} or HadISST \citep{rayner2003}, sea ice with OSI-SAF \citep{lavergne2019} and PIOMAS/GIOMAS \citep{zhang2003piomas}, precipitation with MSWEP v2.8 \citep{beck2019mswep},
and near-surface temperature with Berkeley Earth at 1$^\circ$
\citep{rohde2020} and at 0.25$^\circ$ \citep[BEST-HR;][]{rohde2026besthr},
the latter masked to land. 
Reference products have different uncertainties and temporal coverage. They differ in how they are
constructed (reanalysis, station-based, satellite-based or merged products), in
their uncertainties and in their temporal coverage.
As the biases of
high-resolution models decrease, the choice of the reference becomes an
increasingly large part of the apparent model error: across 176 coupled models,
the root-mean-square difference of the most recent models changes by up to
about 40\,\% depending on the reference dataset, and systematic differences of
more than 15\,\% remain among modern reanalyses \citep{brunner2026three}.
Feather therefore supports more than one reference for a variable. In this
study, near-surface temperature is compared with ERA5 and Berkeley Earth, and
precipitation with ERA5 and MSWEP, and the agreement between two observational
classifications is reported alongside that of the simulations
(Sect.~\ref{sec:kt_classification}). A broader treatment of observational
uncertainty, for example using dataset ensembles \citep{zumwald2020}, is left
for future work.

In addition to the observational and reanalysis datasets, Feather can be configured to compare the EERIE models with two additional benchmarks: the CMIP6 \citep{eyring_overview_2016} and the HighResMIP \citep{haarsma_high_2016} multi-model ensemble. In this study, the EERIE simulations were compared to 47 to 62 CMIP6 models (Appendix Table~\ref{tab:a1}) that were selected based on temporal coverage and availability. 

\subsection{Intermodel and intramodel comparison}
\label{sec:eerie_ensemble}

Intermodel comparisons examine differences between the four model
configurations, whereas intramodel comparisons quantify the variation among
the realizations of one configuration. The members of each configuration are
therefore averaged separately, giving three-member means for IFS-FESOM-ER,
IFS-NEMO-ER and ICON-ESM-ER, while HadGEM3-GC5E-HH is shown as its single
realization (option \texttt{ensemble\_mode: per\_family}). Pooling all ten
members into one ensemble mean would weigh the configurations unequally and
obscure differences in their formulation, such as the absence of
parameterized deep convection in ICON-ESM-ER. With one member, no intramodel
spread can be estimated for HadGEM3-GC5E-HH. The spread calculations and the
comparison with CMIP6 are presented in Sect.~\ref{sec:spread}.

\subsection{Provenance coverage of the application}
\label{sec:eerie_provenance}

Provenance capture was active throughout the ten-member EERIE evaluation. All
743 figures carry a provenance block that links them to their run and records
the files read, the regridding steps and methods, unit conversions and the
selection of benchmark models. The figures were produced in multiple %31 
runs over the course of the framework's development.
The records therefore identify which code revision produced each
figure.
With the \texttt{feather verify} command, Feather results found no stale or unlinked readings.
These results show that Feather can trace each diagnostic output and AI-generated reading back to its data, code and processing. Such checks establish consistency, not correctness: they confirm that a reading belongs to the current figure and that the figure was produced from the recorded inputs, but they do not assess whether the diagnostic, the statistics or the interpretation are scientifically sound (Sects.~\ref{sec:audit} and~\ref{sec:limitations}).
%• 743 figures = 579 core figures in figures/ + 142 added-value figures (87 field and bar figures, 37 AR6-region figures, 18 ocean figures) + 22 SSH figures.
%• 681 readings = 572 core readings + 87 added-value readings + 22 SSH readings. This total includes SSH.
\section{Results and discussion}
\label{sec:results}

This section follows the outputs of Feather for the EERIE ensemble through the stages of the workflow. Sect.~\ref{sec:biasmaps} takes one diagnostic, the per-member bias maps, from the figures and records produced by the diagnostics stage to the reading generated by the analyze stage and its assessment by the authors. Sect.~\ref{sec:spread} shows how the statistics stored in the figure records can be reused for a comparison across figures, here of intermodel and intramodel differences against the CMIP6 distribution, without rereading the model archives. Sect.~\ref{sec:extending} describes how two new diagnostics were added, and Sect.~\ref{sec:readings} 
assess the consistency of the generated readings with the computed statistics and the draft report compiled from them. 

\subsection{Interpreting figures with their records: per-member bias maps}
\label{sec:biasmaps}
 
\begin{figure*}[p]
\centering
\includegraphics[width=0.98\textwidth]{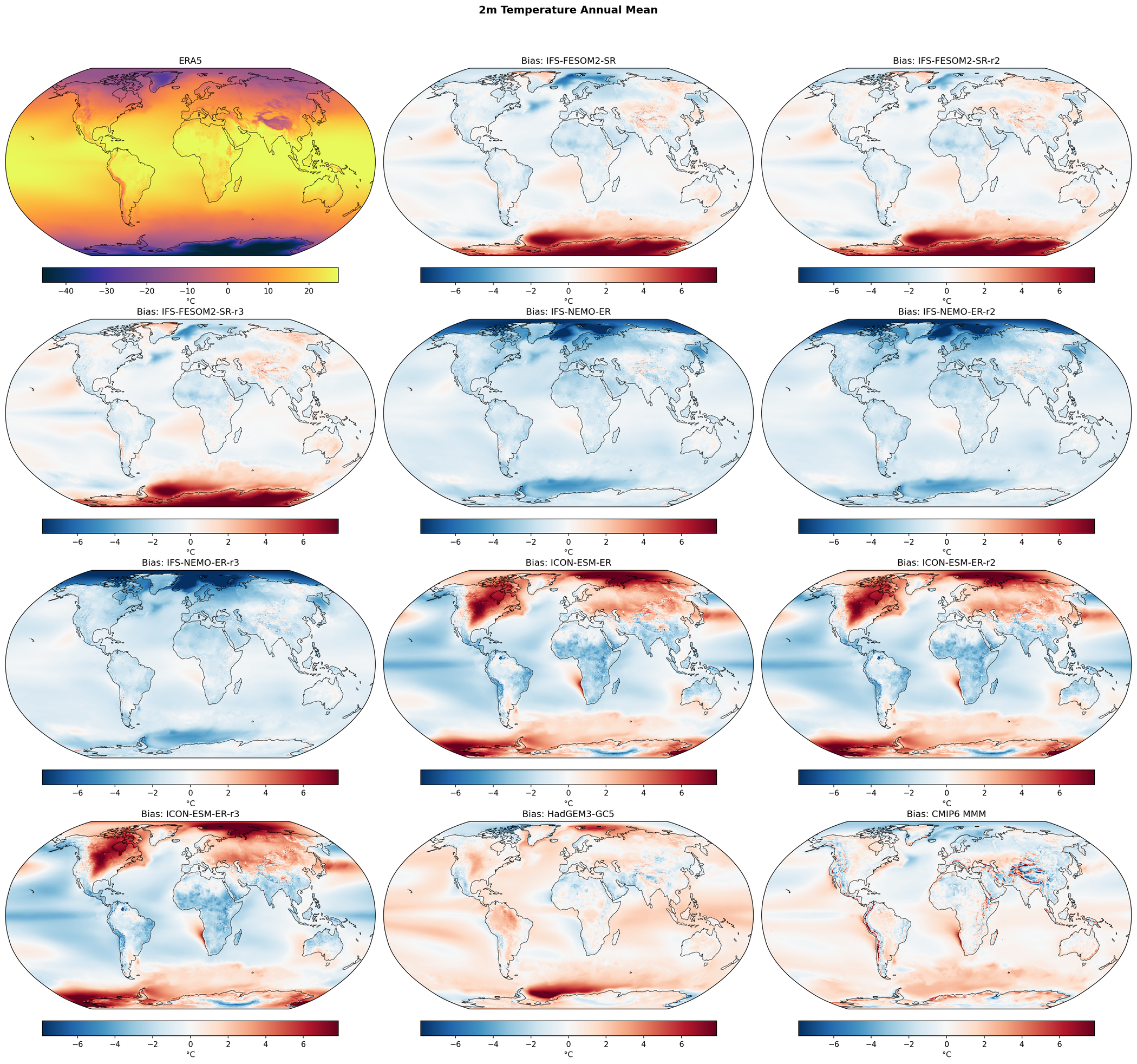}
\caption{Annual-mean near-surface air temperature (1980--2014). ERA5 climatology is followed by biases for the ten EERIE members, grouped by model configuration, and the CMIP6 multi-model mean. All panels use the common $0.25^{\circ}$ grid. Note that IFS-FESOM2-SR is the archive identifier of IFS-FESOM-ER and HadGEM3-GC5 for HadGEM3-GC5E-HH (Table~1).}
\label{fig:tasbias}
\end{figure*}

\begin{figure*}[p]
\centering
\includegraphics[width=0.98\textwidth]{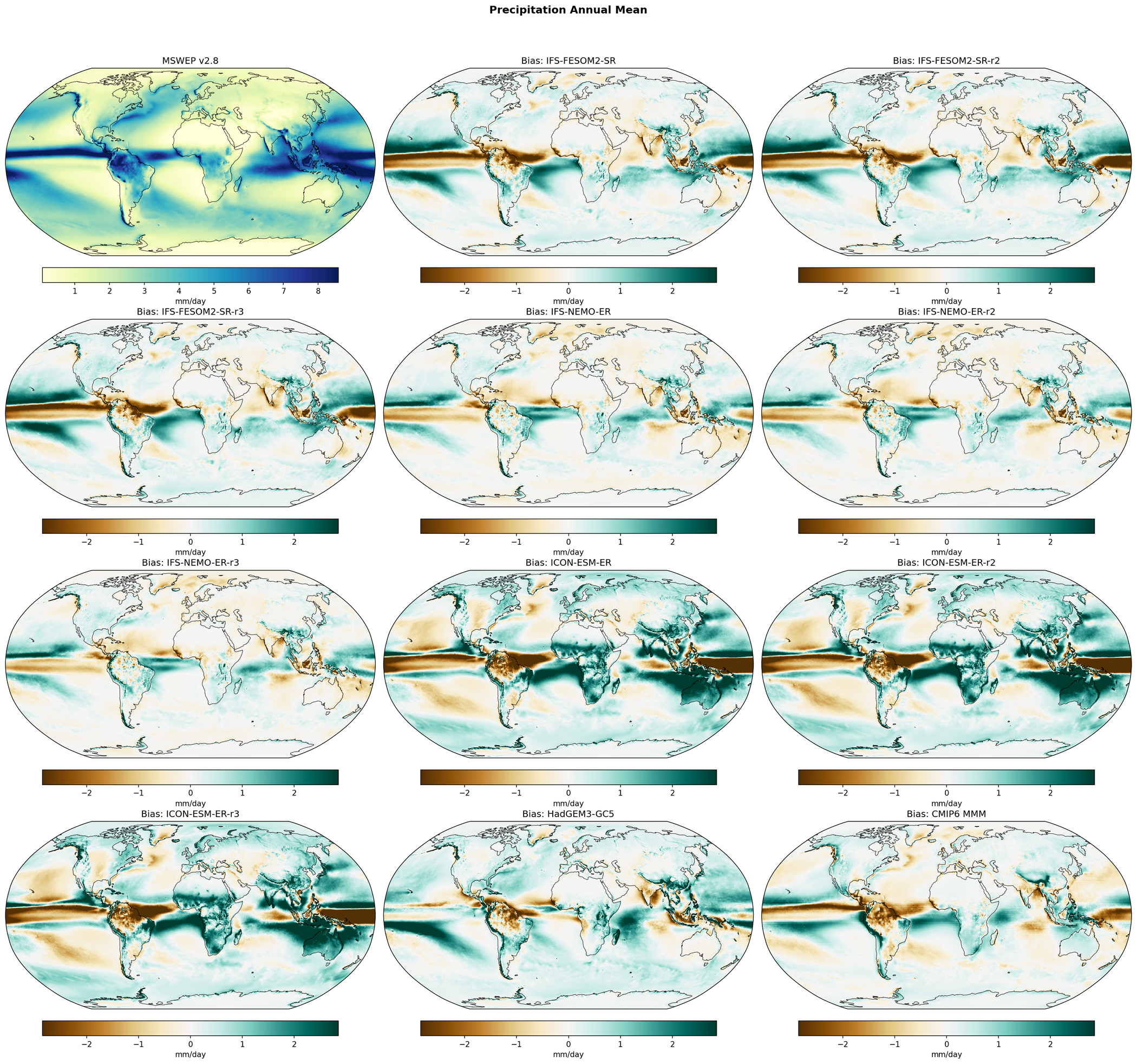}
\caption{As in Fig.~\ref{fig:tasbias}, but for annual-mean precipitation evaluated against MSWEP v2.8.}
\label{fig:prbias}
\end{figure*}

Figures~\ref{fig:tasbias} and~\ref{fig:prbias} show annual near-surface air temperature biases against ERA5 and precipitation biases against MSWEP for 1980--2014. Each figure contains the observational climatology, ten EERIE member-bias panels and the CMIP6 multi-model-mean bias, on a common $0.25^{\circ}$ grid. The diagnostic outputs and their machine-readable records were also supplied to the interpretation stage.

%\noindent\textbf{Feather output (diagnostics stage).}
The global-bias diagnostic produced annual and seasonal bias maps for each variable, with the observational climatology, the bias of each of the ten EERIE members and that of the CMIP6 multi-model mean on the common $0.25^{\circ}$ grid. Figures~\ref{fig:tasbias} and~\ref{fig:prbias} show the annual near-surface air temperature bias against ERA5 and the annual precipitation bias against MSWEP for 1980--2014. Each figure has a machine-readable record whose statistics depend on the diagnostic: the temperature record contains the area-weighted mean bias, the RMSE and the spatial test statistics of each member (Sect.~\ref{sec:statistics}), whereas the precipitation record also contains the pattern correlation, the ratio of spatial standard deviations and separate tropical and extratropical bias components. These records are passed to the analyze stage through the same interface, without prompts specific to the diagnostic. The global mean temperature biases in the record are $-0.03$, $+0.09$ and $+0.06$~K for the three IFS-FESOM2-SR members, $-1.34$, $-1.34$ and $-1.36$~K for IFS-NEMO-ER and $-0.38$, $-0.37$ and $-0.32$~K for ICON-ESM-ER, so that differences between configurations are larger than those between members of the same configuration.

\begin{featherreading}{Excerpt of the reading generated by Feather (analyze stage) for Fig.~\ref{fig:tasbias}}
``The IFS-NEMO-ER model family (IFS-NEMO-ER, IFS-NEMO-ER-r2, IFS-NEMO-ER-r3) exhibits a widespread and strong global cold bias, averaging around -1.3 to -1.4°C, which is the most prominent systematic bias across all evaluated models.'' [\dots] ``The ICON-ESM-ER model family [\dots] shows significant warm biases over northern high-latitude landmasses (e.g., North America, Siberia), often exceeding +4°C, contributing to the highest RMSE values among the EERIE models.'' [\dots] ``The CMIP6 MMM generally shows smaller magnitude biases and the lowest RMSE (1.21°C) compared to individual high-resolution models, likely due to error compensation from ensemble averaging [\dots].''
\end{featherreading}

%\noindent\textbf{Expert assessment.}
The numbers cited in the reading agree with the figure record: the IFS-NEMO-ER members have global mean biases of $-1.34$ to $-1.36$~K, the ICON-ESM-ER members have the largest RMSE of the EERIE members (2.27--2.30~K, against 1.44--1.91~K for the IFS-based members and 1.33~K for HadGEM3-GC5), and the CMIP6 multi-model mean has the lowest RMSE (1.21~K). 
ICON-ESM-ER has warm biases of 2–3 K over northern North America and Siberia in all three members (Fig.~\ref{fig:tasbias}) but its global-mean bias is negative ($-0.32$ to $-0.38$~K), because these regional warm biases are outweighed by a cold bias of about 1.6 K averaged over 30°S–30°N, mainly over the tropical ocean.
The attribution of the low RMSE of the multi-model mean to the compensation of errors is consistent with the known behavior of multi-model means but is not tested by this figure; it is therefore a plausible explanation rather than a result. The reading states temperature differences in $^{\circ}$C, whereas the record uses K; the values are equivalent.

Biases averaged globally conceal important spatial differences. IFS-FESOM-ER
has relatively small temperature biases over much of the globe, but a warm bias
near Antarctica. Coupled models commonly show large surface biases in this
region, which have been associated with errors in atmospheric cloud and
radiation \citep{hyder2018}; such errors are a possible cause of the warm bias
in IFS-FESOM-ER, although this has not been further investigated here. IFS-NEMO-ER has a
widespread cold bias, whereas ICON-ESM-ER shows regional warm and cold biases
of opposite sign.
Precipitation instead exhibits a common equatorial dry band and off-equatorial wet bands, consistent with a split intertropical convergence zone, which remains among the most persistent tropical precipitation errors across successive CMIP generations \citep{tian2020,fiedler2020}. The extratropical mean precipitation bias differs across configurations: approximately 0.01--0.02~mm~d$^{-1}$ in IFS-NEMO-ER, 0.08--0.09 in IFS-FESOM-ER, 0.28 in HadGEM3-GC5 and 0.28--0.29 in ICON-ESM-ER.

\subsection{Reusing stored statistics: intermodel and intramodel differences}
\label{sec:spread}

\begin{figure}[t]
\centering
\includegraphics[width=0.7\textwidth]{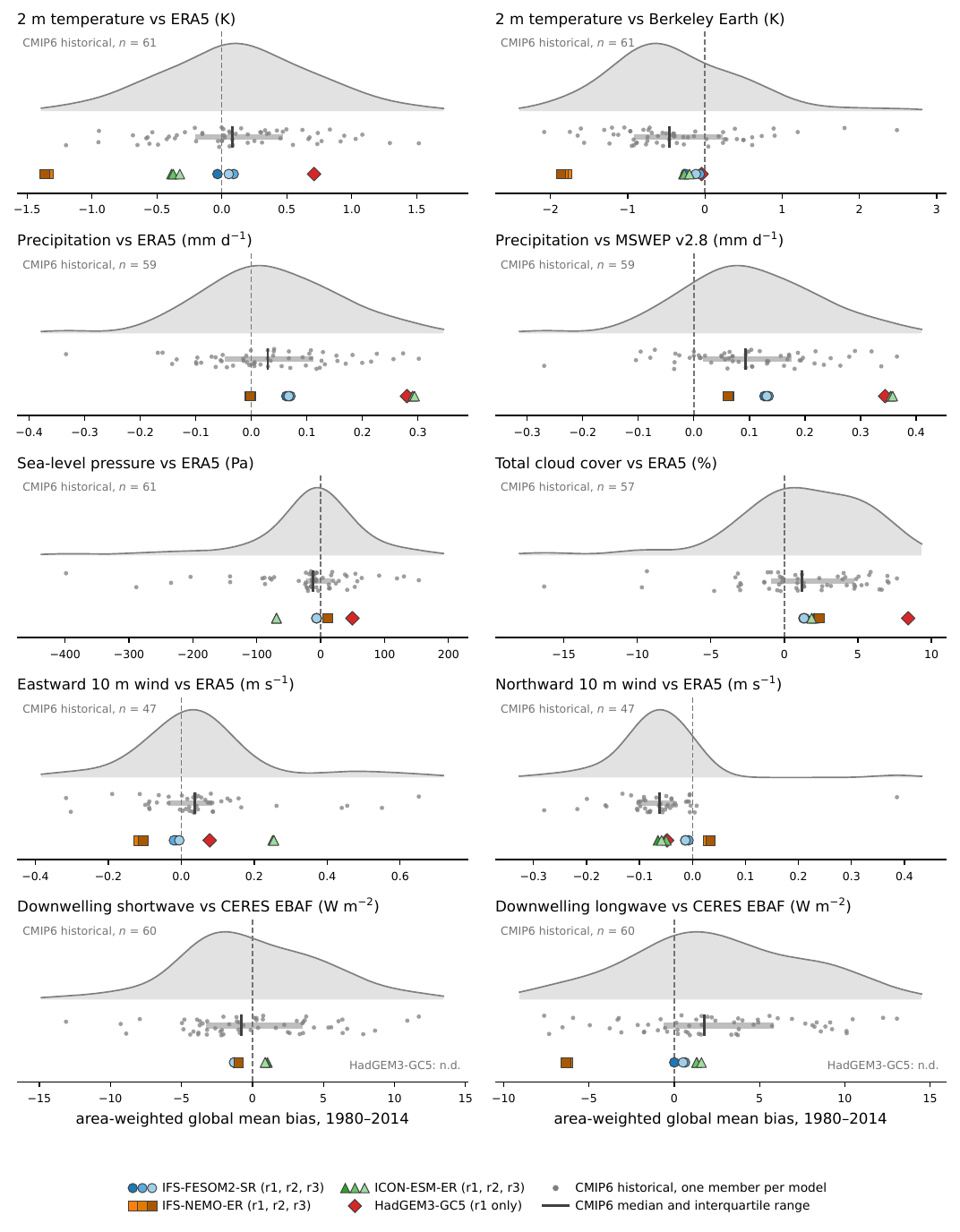}
\caption{Raincloud plots of area-weighted global mean bias for ten variable--reference comparisons over 1980--2014. In each panel, the shaded curve represents the distribution of CMIP6 historical model biases, grey dots show individual CMIP6 models, and the dark bar and tick mark their interquartile range and median. Colored symbols identify individual EERIE members by configuration; their clustering indicates intramodel differences, while separation between configurations indicates intermodel differences. The dashed line denotes zero bias. Axes and units differ by panel; CMIP6 ensemble ranges from 47 to 62 models depending on the variable. Values inconsistent with declared units were excluded for CIESM (precipitation) and for CIESM and FIO-ESM-2-0 (cloud cover). HadGEM3-GC5E-HH has one member and no downwelling radiation values. CMIP6 contributes one member per model; EERIE members differ in start date as well as realization.}
\label{fig:spread}
\end{figure}

Feather's stored outputs can be reused for further analysis without rerunning the diagnostics. As an example, we compared the global mean bias
of each EERIE member with the spread of individual CMIP6 models using raincloud
plots \citep{allen2021raincloud} (Fig.~\ref{fig:spread}). A raincloud plot
combines three views of one distribution: a half-violin showing its density
(the ``cloud''), the individual values as points (the ``rain''), and a box plot
marking the median and interquartile range. Here, each panel shows the CMIP6
distribution for one variable--reference pair, with the EERIE members
overlaid. All values were taken from outputs Feather had already saved: the
EERIE biases from the JSON records of the bias maps, and the CMIP6 biases from
the saved global-mean time series of each CMIP6 model. No model data were
reread. Individual CMIP6 values had been saved for ten of the sixteen
variable--reference pairs, so the figure shows these ten. Because it was made
by a separate plotting script rather than by a Feather diagnostic, the figure
has no LLM reading.

The raincloud plots place the EERIE global mean
biases alongside the distribution of 47 to 62 individual CMIP6 historical
models. 
The intramodel spread, i.e. the differences among the three members of one configuration, is small in every panel. The intermodel spread, i.e. the differences between the configuration means, is usually much larger, so the EERIE models are clearly distinguishable. In a few panels, however, the intermodel spread is also small and some configuration means nearly coincide, for example IFS-FESOM2-SR and IFS-NEMO-ER for downwelling shortwave radiation, and IFS-FESOM2-SR, ICON-ESM-ER and HadGEM3-GC5 for 2 m temperature against Berkeley Earth.
IFS-NEMO-ER has a pronounced cold
bias against ERA5 ($-1.34$~K), colder than any CMIP6 model, and ICON-ESM-ER
has a larger positive precipitation bias than the two IFS configurations,
comparable to that of HadGEM3-GC5. Of the 38 configuration--field
combinations, 36 configuration means lie within the full CMIP6 range and 22
within its interquartile range. The two exceptions lie only slightly outside:
IFS-NEMO-ER for temperature against ERA5 (0.14~K below the CMIP6 minimum) and
HadGEM3-GC5 for cloud cover (8.4\,\%, 0.8 percentage points above the CMIP6
maximum). Because the inferred bias depends on both variable and reference
dataset, differences should be interpreted within each panel.

The widest member range within an EERIE configuration is 4.1 to 52.1 times
smaller than the corresponding CMIP6 interquartile range (median factor about
16). The two measures are not directly comparable: the member range describes
three simulations of one configuration, whereas the interquartile range
describes 47 to 62 different models, and both depend on sample size. Because
r2 and r3 branch from r1 in 1975, the three members share their history up to
that year, and their range is not an independent estimate of internal
variability (Sect.~\ref{sec:limitations}). Finally, these statistics describe
global mean bias only. Regional errors of opposite sign can cancel, so a small
mean bias does not imply a small root-mean-square error or better overall
performance \citep{gleckler2008,knutti2010}; the bias maps
(Figs.~\ref{fig:tasbias} and~\ref{fig:prbias}; Sect.~\ref{sec:biasmaps})
remain necessary for the spatial assessment.

\subsection{Extending the framework: adding new diagnostics}
\label{sec:extending}

Two diagnostics were added to Feather after the core workflow had been established, sea-surface-height (SSH) variability (\texttt{ssh\_variability}) and K\"oppen--Trewartha climate classification (\texttt{climate\_classification}), in order to show how a new scientific analysis is integrated. In Feather, a diagnostic is a Python class that inherits from a common base class, declares its name, title, domain, required variables and dashboard group, and implements two methods: \texttt{compute}, which loads and regrids the data and calculates the statistics, and \texttt{plot}, which produces the figures together with their machine-readable records (Sect.~\ref{sec:registries}). The class is registered with a decorator, after which the diagnostic can be selected in the configuration file and its figures pass through the analyze, report and website stages without further changes. Both diagnostics were specified and reviewed by the authors as domain experts; the code was written with the assistance of an AI coding assistant and is covered by unit tests (Table~\ref{tab:extend}). The SSH diagnostic required a new satellite reference and daily-data processing, whereas the classification reused the existing temperature and precipitation data access and added a classification calculation. In both cases, the figures and their records were generated by the diagnostics stage of Feather, and the readings by its analyze stage. For each diagnostic, excerpts of the generated readings are quoted verbatim and set apart from the text.

\begin{table*}[t]
\centering
\footnotesize
\caption{Implementation requirements and outputs of two diagnostics added to Feather. Summary statistics were recorded for every SSH and climate classification figures.}
\label{tab:extend}
\begin{tabular}{lll}
\toprule
Characteristic & SSH variability & Climate classification \\
\midrule
Diagnostic & \texttt{ssh\_variability} & \texttt{climate\_classification} \\
Variables & \texttt{zos} & \texttt{tas}, \texttt{pr} \\
New reference data & AVISO DT2024 & None \\
New temporal resolution & Daily & None \\
New benchmark subset & CMIP6 \texttt{Omon/zos} & None \\
Scientific calculation & Four SSH measures & 14 climate types \\
Configuration parameters & 10 & 4 \\
Unit tests & 17 & 31 \\
Figures & 22 & 4 \\
Figures with summary statistics & 22/22 & 4/4 \\
\bottomrule
\end{tabular}
\end{table*}

\subsubsection{Sea-surface-height variability}

The \texttt{ssh\_variability} diagnostic was implemented as a subclass of \texttt{DiagnosticBase}
with about 1,000 lines of code, of which the statistical calculations
take about 140 lines, together with 17 unit tests and one script that prepares
the AVISO reference. It inherits the data loading for all members, the
regridding, the summaries for each model family and the writing of figure
records from the existing classes; the provenance capture, the interpretation
by the LLM, the report and the dashboard were used without any change, because
they operate on the figures and records rather than on the diagnostic itself.

\begin{figure*}[t]
\centering
\includegraphics[width=\textwidth]{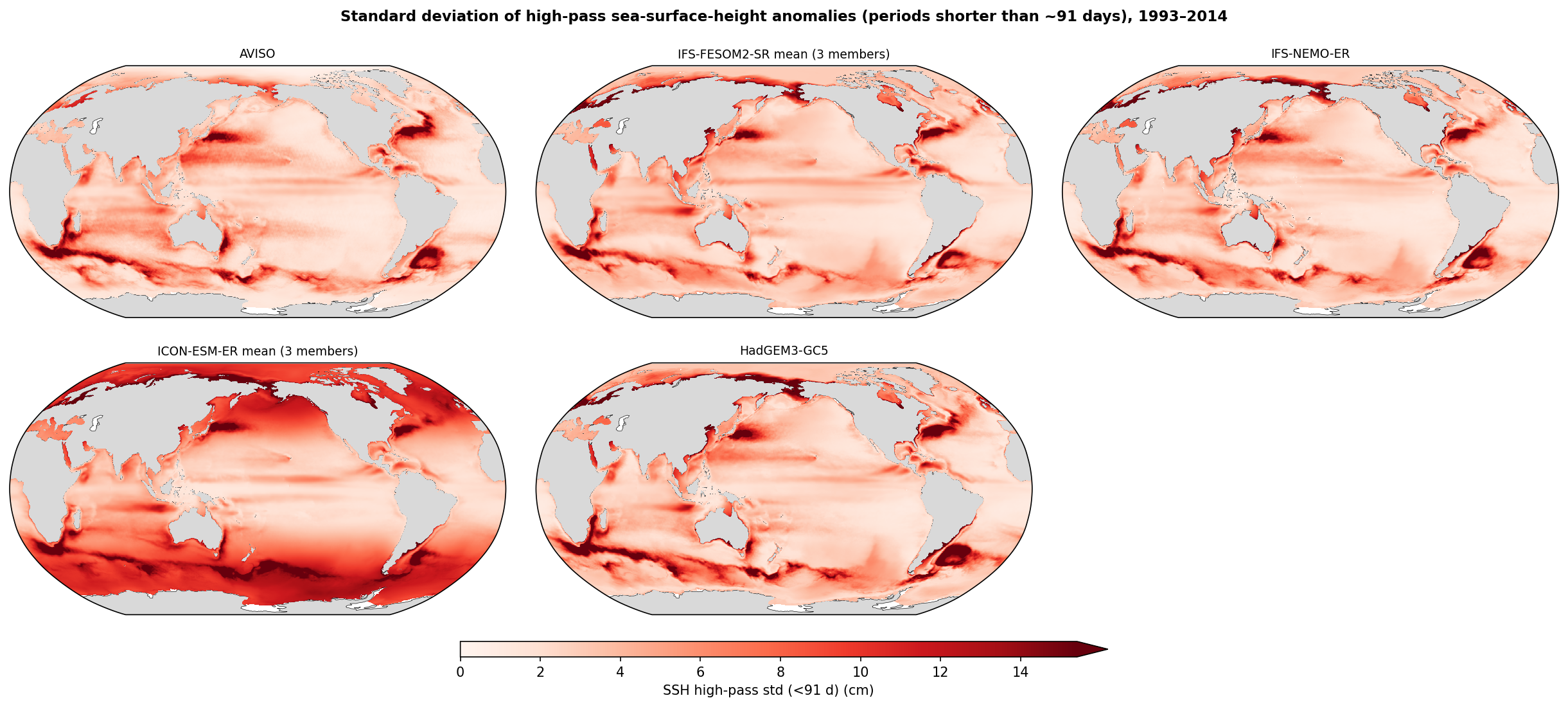}
\caption{Standard deviation of high-pass SSH anomalies over 1993--2014 from daily data, after removing a centered 91-day running mean. AVISO DT2024 is compared with the means of the three IFS-FESOM2-SR and three ICON-ESM-ER members, the single IFS-NEMO-ER member with daily output, and HadGEM3-GC5. Cells with less than 90\,\% observational coverage are masked. Area means are 3.69~cm for AVISO, 3.90~cm for IFS-FESOM2-SR, 3.73~cm for IFS-NEMO-ER, 4.33~cm for HadGEM3-GC5 and 6.62~cm for ICON-ESM-ER.}
\label{fig:ssh}
\end{figure*}

The \texttt{ssh\_variability} diagnostic computes the standard deviation of
SSH for each grid cell and compares it with the absolute dynamic topography
of the DUACS DT2024 multi-mission gridded altimetry product
\citep{cmems2024sealevel,kocha2026dt2024} during the 1993--2014 period. 
This diagnostic includes the time series, anomalies with the seasonal cycle and linear trend removed, and high-pass anomalies obtained by removing a centered 91-day running mean. For this application, Feather produced 22 figures, area-mean statistics in each figure record and NetCDF checkpoints, and also monthly comparisons benchmarked with CMIP6 on a $1^{\circ}$ grid. Figure~\ref{fig:ssh} shows one of these figures, which is the standard deviation of high-pass SSH anomalies from daily data. The area means in its caption are taken from the figure record and were not computed separately for this paper. The record also contains a method note, added to the diagnostic by the authors after inspecting the first results, which states that the AVISO product removes the dynamic atmospheric correction (signals shorter than about 20 days) and that the high-pass variability of ICON-ESM-ER exceeds that of AVISO over whole basins rather than in the boundary currents.

\begin{featherreading}{Excerpt of the reading generated by Feather (analyze stage) for Fig.~\ref{fig:ssh}}
``ICON-ESM-ER (represented by its 3-member mean) significantly overestimates high-frequency SSH variability globally, with an area-mean standard deviation (6.6 cm) nearly double that of AVISO (3.7 cm), largely due to non-mesoscale barotropic signals.'' [\dots] ``The widespread, elevated variability in ICON-ESM-ER is attributed in the metadata to sub-monthly barotropic or inverse-barometer signals [\dots] that are present in the model's SSH output but removed from the AVISO product.'' [\dots] ``IFS-FESOM2-SR mean [\dots] and IFS-NEMO-ER (representing its single shown member, implicitly including IFS-NEMO-ER-r2 and IFS-NEMO-ER-r3 for overall EERIE project context) show the best agreement with AVISO, both exhibiting area-mean standard deviations very close to observations (3.9 cm and 3.7 cm respectively, compared to AVISO's 3.7 cm).''
\end{featherreading}

%\noindent\textbf{Expert assessment.}
The area means cited in the reading agree with the statistics in the figure record after rounding (3.69, 3.90, 3.73, 4.33 and 6.62~cm for AVISO, IFS-FESOM2-SR, IFS-NEMO-ER, HadGEM3-GC5 and ICON-ESM-ER, respectively). The high-pass variability is concentrated along the western boundary currents and the Antarctic Circumpolar Current, which are the regions of highest observed mesoscale eddy activity \citep{chelton2011} and the main target of eddy-rich ocean configurations \citep{hewitt2020}, are shown in AVISO and in all simulations (Fig.~\ref{fig:ssh}).
 Area-mean variability is similar between AVISO and the IFS model configurations, whereas ICON-ESM-ER shows considerably larger high-frequency variance. 
 The attribution of the excess variability of ICON-ESM-ER to barotropic or inverse-barometer signals was not inferred by the model; it reproduces the method note in the record, which is explicitly marked there as not yet verified against sea-level pressure. 
The contrast must be interpreted cautiously because the altimetry product applies a dynamic atmospheric correction that removes part of the short-period barotropic response to wind and pressure forcing \citep{carrere2003}, a signal that may remain in the simulated SSH.
The statement that IFS-NEMO-ER implicitly includes its second and third members is not supported: daily SSH is available only for the first IFS-NEMO-ER member, so this panel shows a single member. Adding the diagnostic did not require changes to the other stages of Feather (analyze, report or website). Apart from the new diagnostic, its tests, its configuration and a script deriving daily SSH from AVISO, only the CMOR reader was extended in order to skip non-CMOR files.

\subsubsection{K\"oppen--Trewartha climate classification}
\label{sec:kt_classification}

\begin{figure*}[t]
\centering
\includegraphics[width=\textwidth]{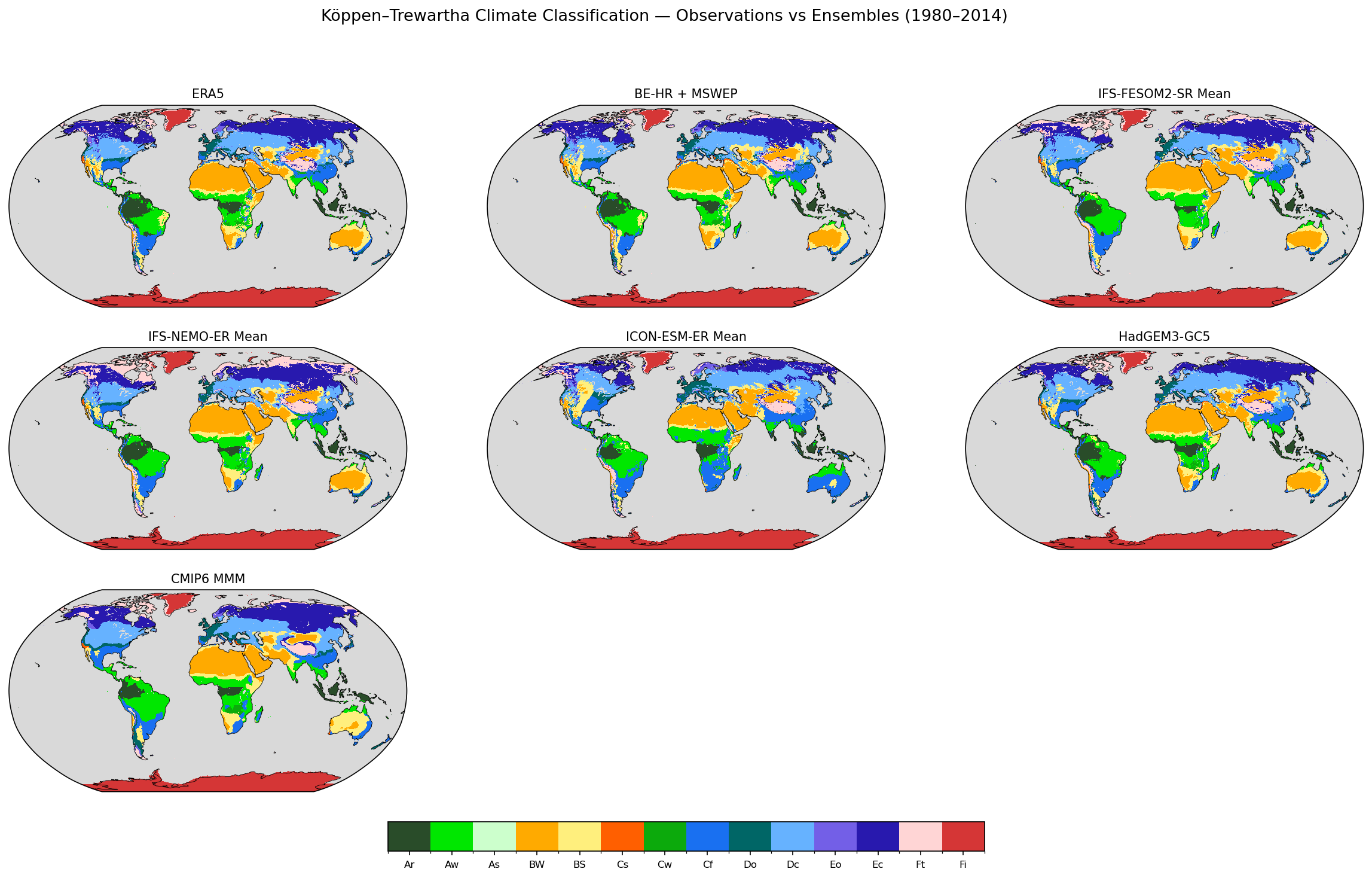}
\caption{K\"oppen--Trewartha climate classification over land for 1980--2014 on a common $0.25^{\circ}$ grid, derived from ERA5, from Berkeley Earth HR temperature combined with MSWEP precipitation (BE-HR + MSWEP), from the three-member means of IFS-FESOM-ER, IFS-NEMO-ER and ICON-ESM-ER, from the single HadGEM3-GC5E-HH member,
and from the CMIP6 multi-model mean (61 models). Each multi-member mean is classified from the cell-wise mean of its member temperature and precipitation climatologies.
The area-weighted agreement with ERA5 is 87.3\,\% for BE-HR + MSWEP, 82.2\,\% for IFS-FESOM-ER, 79.1\,\% for IFS-NEMO-ER, 62.3\,\% for ICON-ESM-ER, 83.6\,\% for HadGEM3-GC5E-HH and 77.3\,\% for the CMIP6 multi-model mean. Colors represent the 14 climate types in the legend.}
\label{fig:kt_classification}
\end{figure*}

The \texttt{climate\_classification} diagnostic assigns each land grid cell to one of 14 climate types from the 1980--2014 monthly climatologies of near-surface temperature and precipitation, following the updated K\"oppen--Trewartha definitions of \citet{belda2014} as applied to regional climate simulations by \citet{remedio2019}. It produced four figures: the classification maps of ERA5, Berkeley Earth combined with MSWEP and the ten EERIE members (Fig.~\ref{fig:kt_classification}), an ensemble comparison, and the land-area fraction of each type as a bar chart and as a table. 

The \texttt{climate\_classification} diagnostic was implemented with 1,319 lines and 31 unit tests and reuses the near-surface temperature and precipitation already loaded for the bias diagnostics. The loading of data, recording and interpreting figures were utilized from the Feather workflow. 

\begin{featherreading}{Excerpt of the reading generated by Feather (analyze stage) for Fig.~\ref{fig:kt_classification}}
``All IFS-FESOM2-SR, IFS-NEMO-ER, and ICON-ESM-ER models systematically underestimate the extent of Tropical Wet (Ar) climate, particularly in the Amazon and Congo basins, replacing it with Tropical Wet-Dry (Aw) savanna.'' [\dots] ``Varying biases exist in arid and semi-arid regions (BW, BS); the IFS-FESOM2-SR ensemble tends to show slightly less extensive BW/BS regions at their boundaries, while ICON-ESM-ER and HadGEM3-GC5 often show more extensive BW.'' [\dots] ``Polar and cold temperate climate zones (Do, Dc, Ec, Ft, Fi) are generally well-represented across all EERIE models, with good agreement on the extent of ice cap (Fi) in Antarctica.''
\end{featherreading}

The assessment was made against the land-area fractions produced by the same run. The tropical statement is correct: the tropical rainforest type (Ar) covers 4.9--5.9\,\% of the land area in the IFS-based and ICON-ESM-ER members against 7.2\,\% in ERA5, while the tropical wet-and-dry type (Aw) is expanded (11.8--13.7\,\% against 10.7\,\%); HadGEM3-GC5E-HH is close to ERA5 for both types (7.1\,\% and 10.9\,\%). The statements on arid and cold climates are not correct. ICON-ESM-ER simulates less, not more, arid desert (BW, 12.5--13.1\,\% against 17.3\,\% in ERA5), mainly because central and eastern Australia is classified as humid subtropical (Cf); the IFS-FESOM2-SR members simulate slightly more BW than ERA5 (18.4--18.7\,\%). The IFS-based configurations also overestimate the polar tundra type (Ft, 7.2--9.2\,\% against 4.6\,\%), and all EERIE members underestimate the boreal continental type (Ec, 9.9--11.9\,\% against 13.2\,\%), so the cold climates are not represented equally well across the models. These errors concern differences in area of a few percent between discrete classes, which are difficult to judge from the maps alone, and they illustrate the need for summary statistics in the figure record (Sect.~\ref{sec:audit}) for verification. 

\subsection{Drafting a report from the readings: the EERIE evaluation report}
\label{sec:readings}

The report is produced in two steps. 
First, the report model (GPT-5.2) plans the report. It receives the 15 diagnostic syntheses in full and the metadata and readings of all 743 figures, shortened to fit the prompt, and is asked to select about ten figures and group them into five to ten thematic sections. The selection criteria, set in the prompt, are scientific importance, clarity of the result, thematic coherence, balance across atmosphere, ocean and sea ice, and agreement or disagreement among the models and with CMIP6. Second, the report model drafts each section.

For the EERIE evaluation, the model proposed seven sections with 13 figures, ranging from added value relative to CMIP6 and cloud–radiation errors to sea ice and modes of variability. It drafted about 8,400 words, which compiled to PDF without manual intervention. However, the plan is not a complete account of the evaluation. Six of the seven sections draw on a single diagnostic each, and none of the global bias maps was selected. The plan reflects the model's choices under the given criteria. Because the plan and figure selection are saved and can be reviewed and edited before the sections are drafted, the selection and the report's scientific claims remain the researcher's responsibility.

\section{Evaluation of AI-assisted interpretations}
\label{sec:audit}

\begin{figure}[t]
\centering
\includegraphics[width=0.85\textwidth]{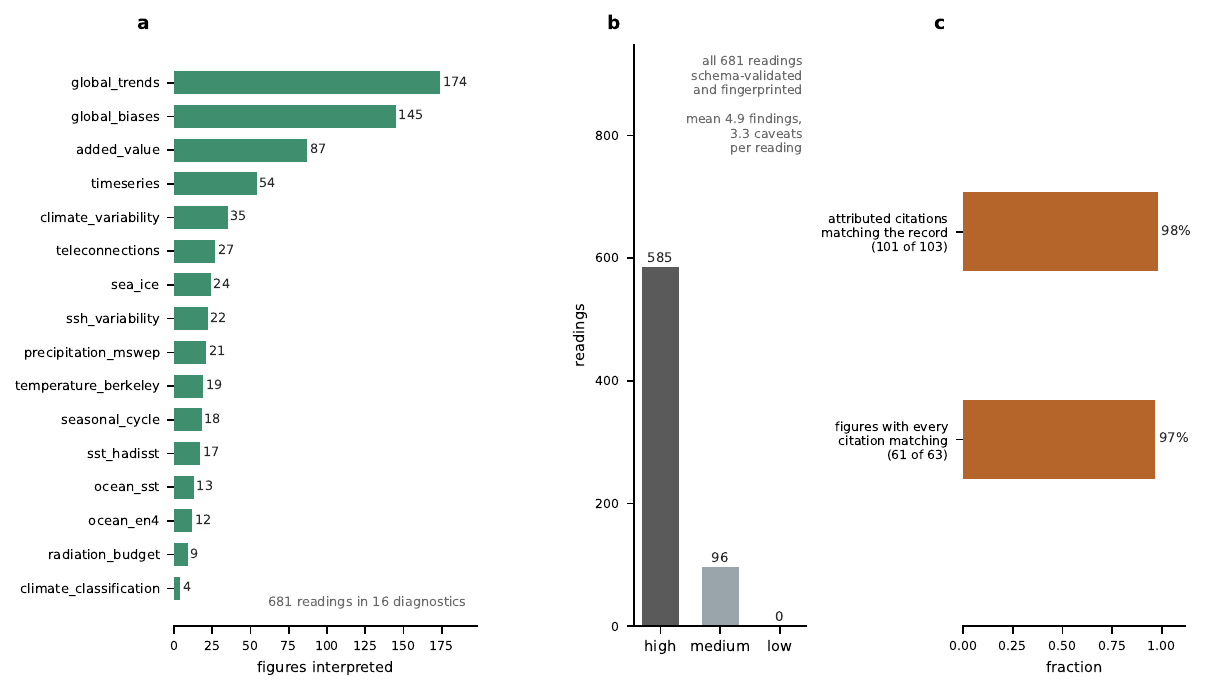}
\caption{Coverage and numerical consistency of LLM-generated interpretations: 
(a) number of figures interpreted by diagnostic; (b) self-assessed confidence from high to low; and 
(c) numerical consistency of explicitly attributed citations with corresponding record. 
}
\label{fig:audit}
\end{figure}

We assessed the coverage, structure and numerical consistency of LLM-generated interpretations (Fig.~\ref{fig:audit}). The evaluation produced a total of 743 figures, which includes 681 LLM-based readings from the ten-member EERIE application.
Numerical consistency was assessed by comparing
every value that a reading explicitly attributes to a named statistic, such as a global mean bias or an RMSE, with the values stored in the corresponding figure record. This check does not verify spatial descriptions, the attribution of a value to a model or panel, units, or physical explanations.

The set of AI-generated readings that was verified contains 681 interpretations. All passed the required response-structure checks and contained an average of 5 key findings and 3 caveats. The LLM assigned high confidence to 585 readings (86\%) and medium confidence to 96 readings (14\%). These confidence labels are assigned by the LLM itself and have not been
compared with an independent measure of accuracy.

Of the 103 values explicitly attributed to recorded statistics across 63
figures, 101 (98\,\%) matched a stored value within 2\,\%, and all checked
values matched for 61 of the 63 figures.
In both exceptions, the reading gives
the recorded value of the correct model truncated instead of rounded (0.002\,K
for 0.0030\,K, and 0.41\,$^{\circ}$C for 0.419\,K), which places it just
outside the tolerance. Agreement with a recorded value does not by itself
confirm that the value was assigned to the correct model, panel or unit. The
records of these readings supplied 2657 global mean bias and root-mean-square
error values, of which about 38\% appear in the readings, indicating
selective use of the available numerical information.

The extraction rule is deliberately strict: it requires a named statistic
followed by ``of'' and a number, and therefore captures only part of the
numerical statements in the readings. A broader parser, which also accepts
values in brackets or after ``='', ``:'', ``is'' or ``around'', extracts 601
statements from 219 readings; 547 of these (91\,\%) agree with a recorded value
within 2\,\%, a further 40 (7\,\%) differ only in the last quoted digit
(truncated values or the bounds of quoted ranges), and 14 (2\,\%) do not match,
about half of them because of parsing errors such as years or scientific
notation. 

The consistency check applies only where a figure record contains summary statistics, which was the case for 413 readings (60\%). The remaining readings belong mostly to time series, seasonal cycles, trend maps and added-value bar charts, whose records carry no summary statistics. Regional patterns and physical explanations inferred from the maps also lie outside the check. 
The numerical check could be extended to test the attribution and units of
each value. If the reading schema returned each numerical claim as a
structured tuple (model or member, panel, region, statistic, value and unit),
the claim could be looked up in the figure record by key, instead of being
matched to any value in the record. Comparative statements such as ``lowest
RMSE'' could then be tested against all values of the same panel, as in
table-based fact checking \citep{zhong2020logical} and the evaluation of
atomic claims \citep{min2023factscore}. Statements about regions could be
checked against area-weighted means over region masks computed from the stored
fields, using the \texttt{regionmask} package on which Feather already
depends, and a second, independent pass of an LLM could flag statements that
are not supported by the record \citep{dhuliawala2024cove,manakul2023selfcheckgpt}.
Related approaches to grounding LLM output in climate information have been
developed for climate services \citep{koldunov2024local,kuznetsov2025climsight},
for questions on climate science \citep{vaghefi2023chatclimate} and for the
fact-checking of climate claims \citep{leippold2025factcheck}. Even with such
checks, the spatial descriptions and physical explanations require review by
experts.
Finally, saved interpretations may persist after figures are changed or removed; fingerprints and the \texttt{feather verify} command help identify readings that no longer correspond to current outputs (Sect.~\ref{sec:provenance}).

\section{Limitations}
\label{sec:limitations}

Feather connects interpretations to calculated statistics, but this does not establish the scientific correctness of a diagnostic or its description. The present numerical evaluation is an external check rather than an integrated pipeline stage. It covers selected numerical claims and cannot verify spatial patterns, physical explanations or all model attributions. Likewise, response-structure checks ensure that the expected information is present, not that it is scientifically correct. AI-generated text can change between runs, and its self-reported confidence is not calibrated. %Scientific review remains essential.
Scientific review remains essential and is an integral part of the Feather
workflow, in which the researcher inspects the outputs of each stage and
revises the configuration where needed.

Feather also reports a paired spatial $t$-test of the area-weighted mean bias
of each climatological bias map and a spatial variance ratio. Because
neighbouring grid cells are strongly correlated, and Kish's effective sample
size accounts only for the unequal cell areas, the number of independent
values is much smaller than the number of grid cells, and the nominal
$p$-values are too small \citep{bretherton1999}. The tests also do not
consider the uncertainty of the climatological mean from internal variability
in time. They are therefore reported in the records for information only 
and the robustness of the biases is assessed instead
from the spread among ensemble members (Sect.~\ref{sec:spread}).

The intermodel and intramodel analysis uses only three realizations for each
of three model configurations. The second and third members were branched
from the first in 1975, rather than initialized independently from distinct
ocean states, so all three members share the same history up to 1975 and had
only five years to diverge before the evaluation period begins. Their spread
therefore represents mainly atmospheric and fast oceanic variability, and
underestimates the internal variability on decadal time scales associated
with the slower ocean. With three members, the member range is also a highly
uncertain estimate of this spread, and it is compared with an interquartile
range across 47 to 62 CMIP6 models, which depends on sample size in a
different way. In addition, the EERIE configurations differ not only in
resolution but also in their physics, coupling and tuning, so the differences
between configurations cannot be attributed specifically to resolution.
CMIP6 multi-model means also differ from EERIE model configuration means in ensemble composition and averaging; cancellation of individual model errors can improve a multi-model mean \citep{knutti2010}. Results therefore depend on the field, reference dataset, spatial domain and aggregation method, and should not be treated as rankings of model quality \citep{knutti2017}.

Several of these limitations depend on the design of the evaluated ensemble rather than on the framework. Feather currently conveys them only through computation notes, configurable caveats and the provenance records; recording
ensemble design (for example, branching and development status) in the
configuration and flagging cases of low signal-to-noise or cancelling regional
biases automatically would make them visible to users, the LLM and the
drafted reports.

\section{Conclusions}
\label{sec:conclusions}

Feather provides a common workflow for reproducible Earth system model evaluation, from data access and diagnostic computation to AI-assisted interpretation, reporting and visualization. This workflow addresses the call for a model evaluation that is systematic, routine and traceable rather than assembled anew for each study \citep{eyring2019}. Each figure is linked to a machine-readable record, which is then interpreted through LLMs. The modular diagnostic interface allows scientists to methodically add analysis while reusing the existing components. The sea-surface-height variability and K\"oppen--Trewartha examples demonstrate this approach with different scientific and data requirements.  To the authors' knowledge, it is the first
evaluation framework in which the interpretation of every diagnostic figure by
an LLM is part of the workflow and remains traceable to the computed
statistics and their provenance. This becomes increasingly important as the
number of simulations grows: kilometre-scale models, large ensembles and,
increasingly, machine-learning emulators that can produce many simulations at
low cost will generate more output than can be inspected figure by figure.

The ten-member EERIE application shows the value of evaluating model
configurations and their individual realizations together. Agreement with
the observational references depends strongly on the variable and, for some
variables, on the reference. For all ten variable--reference pairs shown in
Fig.~\ref{fig:spread}, the range of the area-weighted global mean bias across
configuration means exceeds the mean range among the members of each
configuration.%, by factors of about 9 to 198. 
The differences between
configurations can therefore be identified as systematic even with three
members, although the members were branched from a common simulation in 1975
and their range may underestimate internal variability; quantifying internal
variability more robustly requires larger initial-condition ensembles than are
available here \citep{deser_insights_2020,lehner2020}. The causes of the
systematic differences cannot be attributed to resolution alone, because the
configurations also differ in physics, coupling and tuning; separating these
contributions would require controlled experiments in which only one of them
is changed.

The interpretation workflow generated 681 structured figure descriptions,
each traceable to its figure and record. Of the 103 numerical values that the
descriptions explicitly attribute to recorded statistics, 101 agree with the
stored values within 2\,\%, and the remaining two are truncated rather than
rounded. Pairing each figure with its machine-readable record therefore
allows the LLM to report the computed statistics reliably. About 60\%
of the descriptions (413 of 681) belong to figures whose records contain
summary statistics and can be checked numerically. Adding diagnostic-specific
statistics to the remaining records, such as the amplitude and phase of
seasonal cycles or the trend and variability of time series, would extend
this check to all figures. Further opportunities include returning each
numerical statement as a structured entry (model, region, statistic, value
and unit) so that its attribution can be verified automatically, checking
regional descriptions against area means over region masks, and evaluating
the physical explanations with domain experts. The structured descriptions
also supported the drafting of a scientific report, showing that repetitive
analysis and reporting tasks can be made more efficient while the researcher
retains oversight of the scientific conclusions.

\section*{Code and data availability}

Feather v1.0 is developed at \url{https://github.com/CliDyn/feather} under the
BSD 3-Clause license.
This release
(tag \texttt{1.0}, commit \texttt{8cf0c43}) comprises approximately 59,900
lines of Python in the package and a further 3,200 lines of conversion and
data-preparation scripts, 32 registered diagnostics, 2,966 test functions in
83 test files and 32 experiment configurations. 
The Feather evaluation website for the ten-member EERIE evaluation, with
the figures, metadata, provenance panels and AI-generated readings of all
diagnostics except added value, is archived on Zenodo
\citep{remedio2026featherwebsite}.
The EERIE figures in the website were
produced with earlier commits of the same repository (\texttt{24bb27c},
\texttt{4a97677}, \texttt{8604f04}, \texttt{b625563}, \texttt{aa7757a},
\texttt{481abc6}, \texttt{2092238}, \texttt{8c31ebb} and, for
\texttt{ssh\_variability}, \texttt{bd2095c}), all contained in the history of
the release; the commit behind each figure is recorded in its provenance
block.
These figures used a preliminary Berkeley Earth
0.25$^\circ$ build (12 March 2026), whereas Feather v1.0 reads the April 2026
release \citep{berkeleyearth2026hrdata}.

Feather depends on \texttt{xarray}, \texttt{dask}, \texttt{numpy}, \texttt{scipy}, \texttt{matplotlib}, \texttt{cartopy}, \texttt{healpy}, \texttt{gsw}, \texttt{cfgrib}, \texttt{regionmask}, \texttt{pydantic}, \texttt{google-genai}, \texttt{openai} and the \texttt{nereus} interpolation library (\url{https://github.com/koldunovn/nereus}). 
A Git-commit-pinned \texttt{nereus} revision is needed to guarantee the conservative-remapping capability described in Sect.~\ref{sec:regridding}; the exact commit should be reported with the archived software environment.
Conservative remapping is available in nereus from commit 32c6226 onwards and
is not yet included in a released version (latest release 0.4.1). 

The EERIE evaluation configuration is \texttt{configs/eerie\_10\_mems\_cmip6.yaml}. 
EERIE model output and the CMIP6 and HighResMIP source archives are hosted at DKRZ. 
Benchmark caches are constructed with \texttt{scripts/convert\_pool\_cmip6.py}; 
observational products are listed in Sect.~\ref{sec:eerie_references} and are not redistributed with Feather.
The EERIE simulations are available from the World Data Center for Climate
(WDCC) at DKRZ: IFS-FESOM-ER \citep{ghosh2025eeriefesom}, IFS-NEMO-ER
\citep{monteiro2026eerienemo} and ICON-ESM-ER \citep{kroeger2026eerieicon}.
HadGEM3-GC5E-HH output was obtained from \citep{roberts2024eerie_phase1}. 

The derived data products include panel-level statistics (\texttt{feather\_eerie\_statistics.csv}), 
the portrait inputs and configuration summaries (\texttt{eerie\_portrait\_table.csv}, \texttt{eerie\_configuration\_means.csv}), 
 the individual EERIE and CMIP6
global-mean biases underlying Fig.~\ref{fig:spread} and their summary
statistics (\texttt{eerie\_cmip6\_bias\_distribution.csv},
and the interpretation audit and inventory (\texttt{llm\_layer\_audit.csv}, \texttt{llm\_analysis\_inventory.csv}) are available on request. 
Because the readings were generated by a hosted language model whose
versions change and are retired, they cannot be regenerated exactly at a
later date. The archived evaluation website \citep{remedio2026featherwebsite}
therefore preserves the readings as they were generated: for each of the
601 figures of the 15 diagnostics shown on the dashboard, it contains the
figure, its metadata and summary statistics as a table, its provenance panel
(Feather run and code revision, input datasets, their temporal coverage and
the regridding applied) and the LLM reading, together with the syntheses for
each diagnostic. The readings are stored in the rendered web pages rather
than as separate files. The archived readings, not new model calls, are the
reproducible object.

\section*{Author contributions}
ARR and NK contributed equally to this work. NK, DP, and IK conceived the Feather framework. ARR further developed Feather, performed the EERIE evaluation, and wrote the manuscript. MMR, RG, SKC, and SB contributed to the Feather development and interpretation. TJ gave feedback during the different stages of the development work and contributed to the interpretation. All authors contributed to the writing and revision of the manuscript and approved the final version.

\section*{Competing interests}

The authors declare no competing interests.

\section*{Acknowledgements}
The Feather workflow and the EERIE evaluation website were produced within
the EERIE project (European Eddy-RIch Earth System Models), funded by the
European Union under Horizon Europe grant agreement No~101081383. 
Data storage, technical support, and data hosting were provided by the
 Deutsches Klimarechenzentrum (DKRZ). 
We acknowledge the World Climate Research Programme, which, through
its Working Group on Coupled Modelling, coordinated and promoted CMIP6, and we
thank the climate modelling groups for producing and making available their
model output.
During the preparation of this manuscript, the authors used Claude and ChatGPT (OpenAI) to assist with language editing and to support the development of analysis code. 

\appendix

\clearpage
\section{Diagnostics of the EERIE application}
\label{app:diagnostics}

Table~\ref{tab:diagnostics} and \ref{tab:diagnostics2} lists the 15 diagnostics evaluated for the
ten-member EERIE ensemble, with the variables they use, the reference
datasets, the figures they produce and the statistics stored in their figure
records. The numbers of figures and readings are those of the evaluation
run; all diagnostics except added value are in the archived evaluation
website \citep{remedio2026featherwebsite}. % <- your bib key for the Zenodo record
The table also lists a diagnostic based on added-value \citep{dosio2015}, which compares the squared
error of the EERIE members and family means with that of the CMIP6
multi-model mean, cell by cell and for reference regions. This diagnostic is
not evaluated in this paper and not available in the static dashboard
because its results need more detailed investigation by the scientists
before they are published. The last two rows are the diagnostics added to
demonstrate how Feather is extended (Sect.~4.3).

\begin{table*}[p]
\caption{Diagnostics of the ten-member EERIE evaluation (continued in
Table~\ref{tab:diagnostics2}). Unless noted, models and references are
compared over 1980--2014 on the common 0.25$^\circ$ grid, as annual and
seasonal (DJF, MAM, JJA, SON) means. SD: standard deviation; CRE: cloud radiative effect; MMM: multi-model mean. Fig.: figures
produced; Read.: figures with an LLM reading; Stats: readings whose figure
record contains summary statistics and that can therefore be checked
numerically (Sect.~5).}
\label{tab:diagnostics}
\scriptsize
\setlength{\tabcolsep}{3pt}\renewcommand{\arraystretch}{0.9}
\begin{tabular}{p{3.2cm}p{1.7cm}p{2.6cm}p{3.0cm}p{2.6cm}rrr}
\tophline
\rr Diagnostic & \rr Variables & \rr Reference & \rr Products & \rr Recorded statistics & Fig. & Read. & Stats\\
\middlehline
\texttt{global\_biases} & \rr 18 fields$^{a}$ & \rr ERA5 &
  \rr bias maps of members and family means &
  \rr bias, RMSE, $t$ statistic, variance ratio, relative bias & 145 & 145 & 145\\
\texttt{global\_trends} & \rr as above & \rr ERA5 &
  \rr linear-trend maps &
  \rr mean trend, trend difference, trend RMSE & 180 & 174 & 94\\
\texttt{climate\_variability} & \rr as above & \rr ERA5 &
  \rr SD of deseasonalised, detrended monthly anomalies &
  \rr mean SD, difference, RMSE & 36 & 35 & 35\\
\texttt{seasonal\_cycle} & \rr as above & \rr ERA5 &
  \rr global-mean annual cycle & \rr none & 18 & 18 & 0\\
\texttt{timeseries} & \rr as above & \rr ERA5 &
  \rr global-mean time series & \rr none & 54 & 54 & 0\\
\texttt{teleconnections} & \rr tos, psl, ua & \rr HadISST (tos); ERA5 (psl, ua) &
  \rr ENSO, NAO, SAM, AO, IOD, PDO, QBO$^{c}$: indices, patterns, spectra, seasonal variance &
  \rr SD, variance explained, month of peak variance & 27 & 27 & 18\\
\texttt{temperature\_berkeley} & \rr tas & \rr Berkeley Earth (global 1$^\circ$; high-resolution masked to land) &
  \rr bias and polar maps, zonal profile, Taylor diagram, time series &
  \rr bias, RMSE, correlation, SD ratio, regional bias & 19 & 19 & 7\\
\texttt{precipitation\_mswep} & \rr pr & \rr MSWEP v2.8 &
  \rr bias and relative-bias maps, intensity PDF, zonal profile, time series &
  \rr bias, RMSE, correlation, SD ratio, tropical/extratropical bias & 21 & 21 & 10\\
\texttt{radiation\_budget} & \rr TOA and surface radiative fluxes, tas & \rr CERES EBAF Ed.~4.2.1$^{b}$; ERA5 (tas) &
  \rr net and CRE bias maps, budget bars, imbalance series, Gregory plot &
  \rr bias, RMSE & 9 & 9 & 6\\
\texttt{ocean\_sst} & \rr tos & \rr ESA-CCI SST L4 v3.0.1$^{b}$ &
  \rr bias maps, zonal profile, seasonal cycle, time series &
  \rr bias, RMSE & 13 & 13 & 10\\
\texttt{sst\_hadisst} & \rr tos & \rr HadISST &
  \rr bias and polar maps, zonal profile, Taylor diagram, time series &
  \rr bias, RMSE, correlation, SD ratio & 17 & 17 & 11\\
\texttt{sea\_ice} & \rr siconc, sithick & \rr OSI-SAF CDR v3; PIOMAS, GIOMAS &
  \rr March/September bias maps; area, extent, volume series; seasonal cycles; trends &
  \rr March/September bias and RMSE per hemisphere & 24 & 24 & 10\\
\texttt{ocean\_en4} & \rr thetao, so & \rr EN4 v4.2.2 &
  \rr bias maps at depth levels, Hovm\"oller diagrams, depth-layer series$^{c}$ &
  \rr bias, RMSE & 12 & 12 & 6\\
\bottomhline
\end{tabular}
\belowtable{%
$^{a}$~Surface and TOA fields tas, psl, uas, vas, clt, pr, hfss, hfls, rsds,
rlds, rss, rls, rsscs, rlscs, rst, rlt, rstcs, rltcs; fluxes are compared with
ERA5 in the first five diagnostics and with CERES EBAF in
\texttt{radiation\_budget}.
$^{b}$~Reference available from March 2000 (CERES EBAF) and 1990 (ESA-CCI);
models cover 1980--2014.
$^{c}$~ICON-ESM-ER r1 only (no three-dimensional output of r2, r3).}
\end{table*}

\begin{table*}[p]
\caption{Continuation of Table~\ref{tab:diagnostics}: the added-value
diagnostic, which is not evaluated in this paper, and the two diagnostics
added to demonstrate the extension of Feather (Sect.~4.3). Columns and
abbreviations as in Table~\ref{tab:diagnostics}; the totals cover both
tables.}
\label{tab:diagnostics2}
\scriptsize
\setlength{\tabcolsep}{3pt}\renewcommand{\arraystretch}{0.9}
\begin{tabular}{p{3.2cm}p{1.7cm}p{2.6cm}p{3.0cm}p{2.6cm}rrr}
\tophline
\rr Diagnostic & \rr Variables & \rr Reference & \rr Products & \rr Recorded statistics & Fig. & Read. & Stats\\
\middlehline
\multicolumn{8}{l}{\textit{Implemented, not evaluated in this paper}}\\
\texttt{added\_value} & \rr tas, pr, psl, uas, vas, clt, rlds; tos, siconc & \rr ERA5, Berkeley Earth (tas), MSWEP (pr); ESA-CCI, HadISST, OSI-SAF &
  \rr added value relative to the CMIP6 MMM: maps, regional bars, AR6 regions &
  \rr domain mean, fraction of positive cells & 142$^{a}$ & 87 & 37\\
\middlehline
\multicolumn{8}{l}{\textit{Diagnostics added to demonstrate the extension of Feather (Sect.~4.3)}}\\
\texttt{climate\_classification} & \rr tas, pr & \rr ERA5; Berkeley Earth high-resolution masked to land with MSWEP v2.8 &
  \rr K\"oppen--Trewartha maps (Fig.~7); land-area fraction of each type &
  \rr agreement with ERA5 (\% of land), area fraction of 14 types & 4 & 4 & 4\\
\texttt{ssh\_variability} & \rr zos & \rr AVISO DT2024, 1993--2014$^{b}$ &
  \rr mean SSH; SD of raw, anomaly and high-pass SSH (Fig.~6); daily and monthly; regional means &
  \rr area means, regional SD & 22 & 22 & 22\\
\middlehline
Total & & & & & 743 & 681 & 413\\
\bottomhline
\end{tabular}
\belowtable{%
$^{a}$~Not in the static dashboard.
$^{b}$~Separate run; daily data for eight members, monthly for all ten.}
\end{table*}

\clearpage
\section{The CMIP6 benchmark ensemble}

\footnotesize
\begin{longtable}{lllll}
\caption{The 62 CMIP6 \texttt{historical} models contributing to the multi-model mean for \texttt{tas} over 1980--2014, as recorded in the figure sidecars. One member per model; the variant label is the one present in the converted cache. Institution identifiers and native nominal resolutions are taken from the CMIP6 controlled vocabularies \citep[\texttt{CMIP6\_source\_id.json};][]{wcrp_cvs}. Per-variable membership differs from this list where a model's store for that variable is absent or fails the coverage check, and ranges from 47 to 62 models across the variables evaluated here.}\label{tab:a1}\\
\toprule
Model (\texttt{source\_id}) & Institution(s) & Variant & Atmosphere & Ocean \\
\midrule
\endfirsthead
\toprule
Model (\texttt{source\_id}) & Institution(s) & Variant & Atmosphere & Ocean \\
\midrule
\endhead
\bottomrule
\endfoot
ACCESS-CM2 & CSIRO-ARCCSS & \texttt{r1i1p1f1} & 250 km & 100 km \\
ACCESS-ESM1-5 & CSIRO & \texttt{r1i1p1f1} & 250 km & 100 km \\
AWI-CM-1-1-MR & AWI & \texttt{r1i1p1f1} & 100 km & 25 km \\
AWI-ESM-1-1-LR & AWI & \texttt{r1i1p1f1} & 250 km & 100 km \\
AWI-ESM-1-REcoM & AWI & \texttt{r1i1p1f1} & 250 km & 100 km \\
BCC-CSM2-MR & BCC & \texttt{r1i1p1f1} & 100 km & 50 km \\
BCC-ESM1 & BCC & \texttt{r1i1p1f1} & 250 km & 50 km \\
CAMS-CSM1-0 & CAMS & \texttt{r1i1p1f1} & 100 km & 100 km \\
CAS-ESM2-0 & CAS & \texttt{r1i1p1f1} & 100 km & 100 km \\
CESM2 & NCAR & \texttt{r1i1p1f1} & 100 km & 100 km \\
CESM2-FV2 & NCAR & \texttt{r1i1p1f1} & 250 km & 100 km \\
CESM2-WACCM & NCAR & \texttt{r1i1p1f1} & 100 km & 100 km \\
CESM2-WACCM-FV2 & NCAR & \texttt{r1i1p1f1} & 250 km & 100 km \\
CIESM & THU & \texttt{r1i1p1f1} & 100 km & 50 km \\
CMCC-CM2-HR4 & CMCC & \texttt{r1i1p1f1} & 100 km & 25 km \\
CMCC-CM2-SR5 & CMCC & \texttt{r1i1p1f1} & 100 km & 100 km \\
CMCC-ESM2 & CMCC & \texttt{r1i1p1f1} & 100 km & 100 km \\
CNRM-CM6-1 & CNRM-CERFACS & \texttt{r1i1p1f2} & 250 km & 100 km \\
CNRM-CM6-1-HR & CNRM-CERFACS & \texttt{r1i1p1f2} & 100 km & 25 km \\
CNRM-ESM2-1 & CNRM-CERFACS & \texttt{r1i1p1f2} & 250 km & 100 km \\
CanESM5 & CCCma & \texttt{r1i1p1f1} & 500 km & 100 km \\
CanESM5-CanOE & CCCma & \texttt{r1i1p2f1} & 500 km & 100 km \\
E3SM-1-0 & E3SM-Project, LLNL, UCI, UCSB & \texttt{r1i1p1f1} & 100 km & 50 km \\
E3SM-1-1 & E3SM-Project, RUBISCO & \texttt{r1i1p1f1} & 100 km & 50 km \\
E3SM-1-1-ECA & E3SM-Project & \texttt{r1i1p1f1} & 100 km & 50 km \\
EC-Earth3 & EC-Earth-Consortium & \texttt{r1i1p1f1} & 100 km & 100 km \\
EC-Earth3-AerChem & EC-Earth-Consortium & \texttt{r1i1p1f1} & 100 km & 100 km \\
EC-Earth3-CC & EC-Earth-Consortium & \texttt{r1i1p1f1} & 100 km & 100 km \\
EC-Earth3-Veg & EC-Earth-Consortium & \texttt{r1i1p1f1} & 100 km & 100 km \\
EC-Earth3-Veg-LR & EC-Earth-Consortium & \texttt{r1i1p1f1} & 250 km & 100 km \\
FGOALS-f3-L & CAS & \texttt{r1i1p1f1} & 100 km & 100 km \\
FGOALS-g3 & CAS & \texttt{r1i1p1f1} & 250 km & 100 km \\
FIO-ESM-2-0 & FIO-QLNM & \texttt{r1i1p1f1} & 100 km & 100 km \\
GFDL-CM4 & NOAA-GFDL & \texttt{r1i1p1f1} & 100 km & 25 km \\
GFDL-ESM4 & NOAA-GFDL & \texttt{r1i1p1f1} & 100 km & 50 km \\
GISS-E2-1-G & NASA-GISS & \texttt{r1i1p1f1} & 250 km & 100 km \\
GISS-E2-1-G-CC & NASA-GISS & \texttt{r1i1p1f1} & 250 km & 100 km \\
GISS-E2-1-H & NASA-GISS & \texttt{r1i1p1f1} & 250 km & 100 km \\
HadGEM3-GC31-LL & MOHC, NERC & \texttt{r1i1p1f3} & 250 km & 100 km \\
HadGEM3-GC31-MM & MOHC & \texttt{r1i1p1f3} & 100 km & 25 km \\
ICON-ESM-LR & MPI-M & \texttt{r1i1p1f1} & 250 km & 50 km \\
IITM-ESM & CCCR-IITM & \texttt{r1i1p1f1} & 250 km & 100 km \\
INM-CM4-8 & INM & \texttt{r1i1p1f1} & 100 km & 100 km \\
INM-CM5-0 & INM & \texttt{r1i1p1f1} & 100 km & 50 km \\
IPSL-CM5A2-INCA & IPSL & \texttt{r1i1p1f1} & 500 km & 250 km \\
IPSL-CM6A-LR & IPSL & \texttt{r1i1p1f1} & 250 km & 100 km \\
KACE-1-0-G & NIMS-KMA & \texttt{r1i1p1f1} & 250 km & 100 km \\
KIOST-ESM & KIOST & \texttt{r1i1p1f1} & 250 km & 100 km \\
MCM-UA-1-0 & UA & \texttt{r1i1p1f1} & 250 km & 250 km \\
MIROC-ES2L & MIROC & \texttt{r1i1p1f2} & 500 km & 100 km \\
MIROC6 & MIROC & \texttt{r1i1p1f1} & 250 km & 100 km \\
MPI-ESM-1-2-HAM & HAMMOZ-Consortium & \texttt{r1i1p1f1} & 250 km & 250 km \\
MPI-ESM1-2-HR & MPI-M, DWD, DKRZ & \texttt{r1i1p1f1} & 100 km & 50 km \\
MPI-ESM1-2-LR & MPI-M, AWI, DKRZ, DWD & \texttt{r1i1p1f1} & 250 km & 250 km \\
MRI-ESM2-0 & MRI & \texttt{r1i1p1f1} & 100 km & 100 km \\
NESM3 & NUIST & \texttt{r1i1p1f1} & 250 km & 100 km \\
NorCPM1 & NCC & \texttt{r1i1p1f1} & 250 km & 100 km \\
NorESM2-LM & NCC & \texttt{r1i1p1f1} & 250 km & 100 km \\
NorESM2-MM & NCC & \texttt{r1i1p1f1} & 100 km & 100 km \\
SAM0-UNICON & SNU & \texttt{r1i1p1f1} & 100 km & 100 km \\
TaiESM1 & AS-RCEC & \texttt{r1i1p1f1} & 100 km & 100 km \\
UKESM1-0-LL & MOHC, NERC, NIMS-KMA, NIWA & \texttt{r13i1p1f2} & 250 km & 100 km \\
\end{longtable}
\normalsize

\bibliographystyle{copernicus}
\bibliography{refs}

@article{nurisso2026aqua,
  author  = {Nurisso, M. and von Hardenberg, J. and Cadau, M. and Caprioli, S.
             and Ghinassi, P. and Ghosh, S. and Koldunov, N. and Nazarova, N.
             and Rajput, M. M. and Tovazzi, E. and Davini, P.},
  title   = {{AQUA} v1.0.0: The Application for {QU}ality Assessment for the
             Climate Change Adaptation Digital Twin -- the core engine},
  journal = {Geoscientific Model Development},
  volume  = {19}, pages = {7725--7740}, year = {2026},
  doi     = {10.5194/gmd-19-7725-2026}
}

@article{lauer2025esmvaltool,
  author  = {Lauer, A. and Bock, L. and Hassler, B. and J{\"o}ckel, P.
             and Ruhe, L. and Schlund, M.},
  title   = {Monitoring and benchmarking {E}arth system model simulations with
             {ESMV}al{T}ool v2.12.0},
  journal = {Geoscientific Model Development},
  volume  = {18}, pages = {1169--1188}, year = {2025},
  doi     = {10.5194/gmd-18-1169-2025}
}

@article{righi2020esmvaltool,
  author  = {Righi, M. and Andela, B. and Eyring, V. and Lauer, A. and Predoi, V.
             and Schlund, M. and Vegas-Regidor, J. and Bock, L. and Brötz, B.
             and de Mora, L. and Diblen, F. and Dreyer, L. and Drost, N.
             and Earnshaw, P. and Hassler, B. and Koldunov, N. and Little, B.
             and Loosveldt Tomas, S. and Zimmermann, K.},
  title   = {{E}arth {S}ystem {M}odel {E}valuation {T}ool ({ESMV}al{T}ool) v2.0
             -- technical overview},
  journal = {Geoscientific Model Development},
  volume  = {13}, pages = {1179--1199}, year = {2020},
  doi     = {10.5194/gmd-13-1179-2020}
}

@article{gleckler2008,
  author  = {Gleckler, P. J. and Taylor, K. E. and Doutriaux, C.},
  title   = {Performance metrics for climate models},
  journal = {Journal of Geophysical Research},
  volume  = {113}, pages = {D06104}, year = {2008},
  doi     = {10.1029/2007JD008972}
}

@article{dosio2015,
  author  = {Dosio, A. and Panitz, H.-J. and Schubert-Frisius, M. and L{\"u}thi, D.},
  title   = {Dynamical downscaling of {CMIP5} global circulation models over
             {CORDEX}-{A}frica with {COSMO}-{CLM}},
  journal = {Climate Dynamics},
  volume  = {44}, pages = {2637--2661}, year = {2015},
  doi     = {10.1007/s00382-014-2262-x}
}

@article{jungclaus2022icon,
  author  = {Jungclaus, J. H. and Lorenz, S. J. and Schmidt, H. and others},
  title   = {The {ICON} {E}arth {S}ystem {M}odel {V}ersion 1.0},
  journal = {Journal of Advances in Modeling Earth Systems},
  volume  = {14}, pages = {e2021MS002813}, year = {2022},
  doi     = {10.1029/2021MS002813}
}

@article{korn2022icono,
  author  = {Korn, P. and Br{\"u}ggemann, N. and Jungclaus, J. H. and others},
  title   = {{ICON-O}: The ocean component of the {ICON} {E}arth {S}ystem
             {M}odel---global simulation characteristics and local telescoping
             capability},
  journal = {Journal of Advances in Modeling Earth Systems},
  volume  = {14}, pages = {e2021MS002952}, year = {2022},
  doi     = {10.1029/2021MS002952}
}

@article{xavier2026gc5,
  author  = {Xavier, P. and Willett, M. and Graham, T. and others},
  title   = {Assessment of the {M}et {O}ffice {G}lobal {C}oupled model
             version 5 ({GC5}) configurations},
  journal = {EGUsphere [preprint]},
  year    = {2026},
  doi     = {10.5194/egusphere-2026-4281}
}

@misc{wcrp_cvs,
  author       = {{WCRP-CMIP}},
  title        = {{CMIP6} {C}ontrolled {V}ocabularies (\texttt{CMIP6\_source\_id.json})},
  howpublished = {\url{https://github.com/WCRP-CMIP/CMIP6_CVs}},
  year         = {2024}
}

@misc{eerie_models,
  author = {{EERIE Consortium}},
  title = {Our models},
  year = {n.d.},
  howpublished = {\url{https://eerie-project.eu/research/modelling/our-models/}},
  note = {Accessed 8 October 2026}
}

@article{remedio2019,
  author  = {Remedio, Armelle Reca and Teichmann, Claas and Buntemeyer, Lars and
             Sieck, Kevin and Weber, Torsten and Rechid, Diana and Hoffmann, Peter and
             Nam, Christine and Kotova, Lola and Jacob, Daniela},
  title   = {Evaluation of New {CORDEX} Simulations Using an Updated
             {K{\"o}ppen--Trewartha} Climate Classification},
  journal = {Atmosphere},
  volume  = {10},
  number  = {11},
  pages   = {726},
  year    = {2019},
  doi     = {10.3390/atmos10110726}
}

@inproceedings{li2023blip2,
  title     = {{BLIP-2}: Bootstrapping Language-Image
               Pre-training with Frozen Image Encoders
               and Large Language Models},
  author    = {Li, Junnan and Li, Dongxu and
               Savarese, Silvio and Hoi, Steven},
  booktitle = {Proceedings of the 40th International
               Conference on Machine Learning},
  volume    = {202},
  pages     = {19730--19742},
  year      = {2023},
  publisher = {PMLR},
  url       = {https://proceedings.mlr.press/v202/li23q.html}
}

@inproceedings{liu2023visual,
  title     = {Visual Instruction Tuning},
  author    = {Liu, Haotian and Li, Chunyuan and
               Wu, Qingyang and Lee, Yong Jae},
  booktitle = {Advances in Neural Information
               Processing Systems},
  volume    = {36},
  year      = {2023},
  url       = {https://arxiv.org/abs/2304.08485}
}

@article{deser_insights_2020,
	title = {Insights from {Earth} system model initial-condition large ensembles and future prospects},
	volume = {10},
	issn = {1758-6798},
	url = {https://doi.org/10.1038/s41558-020-0731-2},
	doi = {10.1038/s41558-020-0731-2},
	number = {4},
	journal = {Nature Climate Change},
	author = {Deser, C. and Lehner, F. and Rodgers, K. B. and Ault, T. and Delworth, T. L. and DiNezio, P. N. and Fiore, A. and Frankignoul, C. and Fyfe, J. C. and Horton, D. E. and Kay, J. E. and Knutti, R. and Lovenduski, N. S. and Marotzke, J. and McKinnon, K. A. and Minobe, S. and Randerson, J. and Screen, J. A. and Simpson, I. R. and Ting, M.},
	month = apr,
	year = {2020},
	pages = {277--286},
}

@article{maher_more_2021,
	title = {More accurate quantification of model-to-model agreement in externally forced climatic responses over the coming century},
	volume = {12},
	issn = {2041-1723},
	url = {https://www.nature.com/articles/s41467-020-20635-w},
	doi = {10.1038/s41467-020-20635-w},
	language = {en},
	number = {1},
	urldate = {2026-11-06},
	journal = {Nature Communications},
	author = {Maher, Nicola and Power, Scott B. and Marotzke, Jochem},
	month = feb,
	year = {2021},
	pages = {788},
}

@misc{dunne_evolving_2024,
	title = {An evolving {Coupled} {Model} {Intercomparison} {Project} phase 7 ({CMIP7}) and {Fast} {Track} in support of future climate assessment},
	copyright = {https://creativecommons.org/licenses/by/4.0/},
	url = {https://egusphere.copernicus.org/preprints/2024/egusphere-2024-3874/},
	doi = {10.5194/egusphere-2024-3874},
	language = {en},
	urldate = {2026-11-10},
	publisher = {Climate and Earth system modeling},
	author = {Dunne, John Patrick and Hewitt, Helene T. and Arblaster, Julie and Bonou, Frédéric and Boucher, Olivier and Cavazos, Tereza and Durack, Paul J. and Hassler, Birgit and Juckes, Martin and Miyakawa, Tomoki and Mizielinski, Matthew and Naik, Vaishali and Nicholls, Zebedee and O’Rourke, Eleanor and Pincus, Robert and Sanderson, Benjamin M. and Simpson, Isla R. and Taylor, Karl E.},
	month = dec,
	year = {2024},
}

@article{hoffman_rapid_2026,
	title = {Rapid {Evaluation} {Framework} for the {CMIP7} {Assessment} {Fast} {Track}},
	volume = {19},
	copyright = {https://creativecommons.org/licenses/by/4.0/},
	issn = {1991-9603},
	url = {https://gmd.copernicus.org/articles/19/7415/2026/},
	doi = {10.5194/gmd-19-7415-2026},
	language = {en},
	number = {15},
	urldate = {2026-11-10},
	journal = {Geoscientific Model Development},
	author = {Hoffman, Forrest M. and Hassler, Birgit and Swaminathan, Ranjini and Lewis, Jared and Andela, Bouwe and Collier, Nathan and Hegedűs, Dóra and Lee, Jiwoo and Pascoe, Charlotte and Pflüger, Mika and Stockhause, Martina and Ullrich, Paul and Xu, Min and Bock, Lisa and Chun, Felicity and Gier, Bettina K. and Kelley, Douglas I. and Lauer, Axel and Lenhardt, Julien and Schlund, Manuel and Sreeush, Mohanan G. and Weigel, Katja and Blockley, Ed and Beadling, Rebecca and Beucher, Romain and Dugassa, Demiso D. and Lembo, Valerio and Lu, Jianhua and Brands, Swen and Tjiputra, Jerry and Malinina, Elizaveta and Medeiros, Brian and Scoccimarro, Enrico and Walton, Jeremy and Kershaw, Phil and Lanfer Marquez, André and Roberts, Malcolm J. and O'Rourke, Eleanor and Dingley, Beth and Turner, Briony and Hewitt, Helene and Dunne, John P.},
	month = aug,
	year = {2026},
	pages = {7415--7455},
}

@article{eyring_overview_2016,
	title = {Overview of the {Coupled} {Model} {Intercomparison} {Project} {Phase} 6 ({CMIP6}) experimental design and organization},
	volume = {9},
	copyright = {https://creativecommons.org/licenses/by/3.0/},
	issn = {1991-9603},
	url = {https://gmd.copernicus.org/articles/9/1937/2016/},
	doi = {10.5194/gmd-9-1937-2016},
	language = {en},
	number = {5},
	urldate = {2026-06-01},
	journal = {Geoscientific Model Development},
	author = {Eyring, Veronika and Bony, Sandrine and Meehl, Gerald A. and Senior, Catherine A. and Stevens, Bjorn and Stouffer, Ronald J. and Taylor, Karl E.},
	month = may,
	year = {2016},
	pages = {1937--1958},
}

@article{wild_global_2020,
	title = {The global energy balance as represented in {CMIP6} climate models},
	volume = {55},
	issn = {0930-7575, 1432-0894},
	url = {https://link.springer.com/10.1007/s00382-020-05282-7},
	doi = {10.1007/s00382-020-05282-7},
	language = {en},
	number = {3-4},
	urldate = {2026-06-01},
	journal = {Climate Dynamics},
	author = {Wild, Martin},
	month = aug,
	year = {2020},
	pages = {553--577},
}

@article{haarsma_high_2016,
	title = {High {Resolution} {Model} {Intercomparison} {Project} ({HighResMIP} v1.0) for {CMIP6}},
	volume = {9},
	issn = {1991-959X},
	url = {https://gmd.copernicus.org/articles/9/4185/2016/},
	doi = {10.5194/gmd-9-4185-2016},
	language = {English},
	number = {11},
	urldate = {2026-06-01},
	journal = {Geoscientific Model Development},
	publisher = {Copernicus GmbH},
	author = {Haarsma, Reindert J. and Roberts, Malcolm J. and Vidale, Pier Luigi and Senior, Catherine A. and Bellucci, Alessio and Bao, Qing and Chang, Ping and Corti, Susanna and Fučkar, Neven S. and Guemas, Virginie and von Hardenberg, Jost and Hazeleger, Wilco and Kodama, Chihiro and Koenigk, Torben and Leung, L. Ruby and Lu, Jian and Luo, Jing-Jia and Mao, Jiafu and Mizielinski, Matthew S. and Mizuta, Ryo and Nobre, Paulo and Satoh, Masaki and Scoccimarro, Enrico and Semmler, Tido and Small, Justin and von Storch, Jin-Song},
	month = nov,
	year = {2016},
	pages = {4185--4208},
}

@misc{ghosh_century-long_2026,
	title = {Century-long kilometre-scale {Ocean} eddy-rich global climate simulation with the coupled {IFS} {CY48R1} – {FESOM} 2.5 model},
	copyright = {https://creativecommons.org/licenses/by/4.0/},
	url = {https://egusphere.copernicus.org/preprints/2026/egusphere-2026-1289/},
	doi = {10.5194/egusphere-2026-1289},
	language = {en},
	urldate = {2026-06-01},
	publisher = {Climate and Earth system modeling},
	author = {Ghosh, Rohit and Cheedela, Suvarchal Kumar and Beyer, Sebastian and Koldunov, Nikolay and Berzina, Stella and Delpech, Audrey and Loza, Svetlana and Wikramage, Chathurika and Libera, Stephy and Aengenheyster, Matthias and John, Amal and Remedio, Armelle and Scholz, Patrick and Sidorenko, Dmitry and Streffing, Jan and Wachsmann, Fabian and Jung, Thomas},
	month = may,
	year = {2026},
}

@article{hyder2018,
  author  = {Hyder, Patrick and Edwards, John M. and Allan, Richard P. and Hewitt, Helene T. and Bracegirdle, Thomas J. and Gregory, Jonathan M. and Wood, Richard A. and Meijers, Andrew J. S. and Mulcahy, Jane and Field, Paul and Furtado, Kalli and Bodas-Salcedo, Alejandro and Williams, Keith D. and Copsey, Dan and Josey, Simon A. and Liu, Chunlei and Roberts, Chris D. and Sanchez, Claudio and Ridley, Jeff and Thorpe, Livia and Hardiman, Steven C. and Mayer, Michael and Berry, David I. and Belcher, Stephen E.},
  title   = {Critical Southern Ocean climate model biases traced to atmospheric model cloud errors},
  journal = {Nature Communications},
  volume  = {9},
  pages   = {3625},
  year    = {2018},
  doi     = {10.1038/s41467-018-05634-2}
}

@article{tian2020,
  author  = {Tian, Baijun and Dong, Xinyu},
  title   = {The Double-ITCZ Bias in CMIP3, CMIP5, and CMIP6 Models Based on Annual Mean Precipitation},
  journal = {Geophysical Research Letters},
  volume  = {47},
  pages   = {e2020GL087232},
  year    = {2020},
  doi     = {10.1029/2020GL087232}
}

@article{fiedler2020,
  author  = {Fiedler, Stephanie and Crueger, Traute and D’Agostino, Roberta and Peters, Karsten and Becker, Tobias and Leutwyler, David and Paccini, Laura and Burdanowitz, Jörg and Buehler, Stefan A. and Cortes, Alejandro Uribe and Dauhut, Thibaut and Dommenget, Dietmar and Fraedrich, Klaus and Jungandreas, Leonore and Maher, Nicola and Naumann, Ann Kristin and Rugenstein, Maria and Sakradzija, Mirjana and Schmidt, Hauke and Sielmann, Frank and Stephan, Claudia and Timmreck, Claudia and Zhu, Xiuhua and Stevens, Bjorn},
  title   = {Simulated Tropical Precipitation Assessed across Three Major Phases of the Coupled Model Intercomparison Project (CMIP)},
  journal = {Monthly Weather Review},
  volume  = {148},
  pages   = {3653--3680},
  year    = {2020},
  doi     = {10.1175/MWR-D-19-0404.1}
}

@article{beck2019mswep,
  author  = {Beck, Hylke E. and Wood, Eric F. and Pan, Ming and Fisher, Colby K. and Miralles, Diego G. and van Dijk, Albert I. J. M. and McVicar, Tim R. and Adler, Robert F.},
  title   = {MSWEP V2 Global 3-Hourly 0.1° Precipitation: Methodology and Quantitative Assessment},
  journal = {Bulletin of the American Meteorological Society},
  volume  = {100},
  pages   = {473--500},
  year    = {2019},
  doi     = {10.1175/BAMS-D-17-0138.1}
}

@article{knutti2010,
  author  = {Knutti, Reto and Furrer, Reinhard and Tebaldi, Claudia and Cermak, Jan and Meehl, Gerald A.},
  title   = {Challenges in Combining Projections from Multiple Climate Models},
  journal = {Journal of Climate},
  volume  = {23},
  pages   = {2739--2758},
  year    = {2010},
  doi     = {10.1175/2009JCLI3361.1}
}

@article{lehner2020,
  author  = {Lehner, Flavio and Deser, Clara and Maher, Nicola and Marotzke, Jochem and Fischer, Erich M. and Brunner, Lukas and Knutti, Reto and Hawkins, Ed},
  title   = {Partitioning climate projection uncertainty with multiple large ensembles and CMIP5/6},
  journal = {Earth System Dynamics},
  volume  = {11},
  pages   = {491--508},
  year    = {2020},
  doi     = {10.5194/esd-11-491-2020}
}

@article{hewitt2020,
  author  = {Hewitt, Helene T. and Roberts, Malcolm and Mathiot, Pierre and Biastoch, Arne and Blockley, Ed and Chassignet, Eric P. and Fox-Kemper, Baylor and Hyder, Pat and Marshall, David P. and Popova, Ekaterina and Treguier, Anne-Marie and Zanna, Laure and Yool, Andrew and Yu, Yongqiang and Beadling, Rebecca and Bell, Mike and Kuhlbrodt, Till and Arsouze, Thomas and Bellucci, Alessio and Castruccio, Fred and Gan, Bolan and Putrasahan, Dian and Roberts, Christopher D. and Van Roekel, Luke and Zhang, Qiuying},
  title   = {Resolving and Parameterising the Ocean Mesoscale in Earth System Models},
  journal = {Current Climate Change Reports},
  volume  = {6},
  pages   = {137--152},
  year    = {2020},
  doi     = {10.1007/s40641-020-00164-w}
}

@article{carrere2003,
  author  = {Carrère, Loren and Lyard, Florent},
  title   = {Modeling the barotropic response of the global ocean to atmospheric wind and pressure forcing - comparisons with observations},
  journal = {Geophysical Research Letters},
  volume  = {30},
  year    = {2003},
  doi     = {10.1029/2002GL016473}
}

@article{chelton2011,
  author  = {Chelton, Dudley B. and Schlax, Michael G. and Samelson, Roger M.},
  title   = {Global observations of nonlinear mesoscale eddies},
  journal = {Progress in Oceanography},
  volume  = {91},
  pages   = {167--216},
  year    = {2011},
  doi     = {10.1016/j.pocean.2011.01.002}
}

@article{belda2014,
  author  = {Belda, M and Holtanová, E and Halenka, T and Kalvová, J},
  title   = {Climate classification revisited: from Köppen to Trewartha},
  journal = {Climate Research},
  volume  = {59},
  pages   = {1--13},
  year    = {2014},
  doi     = {10.3354/cr01204}
}

@article{irving2016,
  author  = {Irving, Damien},
  title   = {A Minimum Standard for Publishing Computational Results in the Weather and Climate Sciences},
  journal = {Bulletin of the American Meteorological Society},
  volume  = {97},
  pages   = {1149--1158},
  year    = {2016},
  doi     = {10.1175/BAMS-D-15-00010.1}
}

@article{wilkinson2016,
  author  = {Wilkinson, Mark D. and Dumontier, Michel and Aalbersberg, IJsbrand Jan and Appleton, Gabrielle and Axton, Myles and Baak, Arie and Blomberg, Niklas and Boiten, Jan-Willem and da Silva Santos, Luiz Bonino and Bourne, Philip E. and Bouwman, Jildau and Brookes, Anthony J. and Clark, Tim and Crosas, Mercè and Dillo, Ingrid and Dumon, Olivier and Edmunds, Scott and Evelo, Chris T. and Finkers, Richard and Gonzalez-Beltran, Alejandra and Gray, Alasdair J.G. and Groth, Paul and Goble, Carole and Grethe, Jeffrey S. and Heringa, Jaap and ’t Hoen, Peter A.C and Hooft, Rob and Kuhn, Tobias and Kok, Ruben and Kok, Joost},
  title   = {The FAIR Guiding Principles for scientific data management and stewardship},
  journal = {Scientific Data},
  volume  = {3},
  year    = {2016},
  doi     = {10.1038/sdata.2016.18}
}

@article{hersbach2020,
  author  = {Hersbach, Hans and Bell, Bill and Berrisford, Paul and Hirahara, Shoji and Horányi, András and Muñoz‐Sabater, Joaquín and Nicolas, Julien and Peubey, Carole and Radu, Raluca and Schepers, Dinand and Simmons, Adrian and Soci, Cornel and Abdalla, Saleh and Abellan, Xavier and Balsamo, Gianpaolo and Bechtold, Peter and Biavati, Gionata and Bidlot, Jean and Bonavita, Massimo and De Chiara, Giovanna and Dahlgren, Per and Dee, Dick and Diamantakis, Michail and Dragani, Rossana and Flemming, Johannes and Forbes, Richard and Fuentes, Manuel and Geer, Alan and Haimberger, Leo and Healy, Sean},
  title   = {The ERA5 global reanalysis},
  journal = {Quarterly Journal of the Royal Meteorological Society},
  volume  = {146},
  pages   = {1999--2049},
  year    = {2020},
  doi     = {10.1002/qj.3803}
}

@article{loeb2018,
  author  = {Loeb, Norman G. and Doelling, David R. and Wang, Hailan and Su, Wenying and Nguyen, Cathy and Corbett, Joseph G. and Liang, Lusheng and Mitrescu, Cristian and Rose, Fred G. and Kato, Seiji},
  title   = {Clouds and the Earth's Radiant Energy System (CERES) Energy Balanced and Filled (EBAF) Top-of-Atmosphere (TOA) Edition-4.0 Data Product},
  journal = {Journal of Climate},
  volume  = {31},
  pages   = {895--918},
  year    = {2018},
  doi     = {10.1175/JCLI-D-17-0208.1}
}

@article{good2013en4,
  author  = {Good, Simon A. and Martin, Matthew J. and Rayner, Nick A.},
  title   = {EN4: Quality controlled ocean temperature and salinity profiles and monthly objective analyses with uncertainty estimates},
  journal = {Journal of Geophysical Research: Oceans},
  volume  = {118},
  pages   = {6704--6716},
  year    = {2013},
  doi     = {10.1002/2013JC009067}
}

@article{merchant2019,
  author  = {Merchant, Christopher J. and Embury, Owen and Bulgin, Claire E. and Block, Thomas and Corlett, Gary K. and Fiedler, Emma and Good, Simon A. and Mittaz, Jonathan and Rayner, Nick A. and Berry, David and Eastwood, Steinar and Taylor, Michael and Tsushima, Yoko and Waterfall, Alison and Wilson, Ruth and Donlon, Craig},
  title   = {Satellite-based time-series of sea-surface temperature since 1981 for climate applications},
  journal = {Scientific Data},
  volume  = {6},
  year    = {2019},
  doi     = {10.1038/s41597-019-0236-x}
}

@article{rayner2003,
  author  = {Rayner, N. A. and Parker, D. E. and Horton, E. B. and Folland, C. K. and Alexander, L. V. and Rowell, D. P. and Kent, E. C. and Kaplan, A.},
  title   = {Global analyses of sea surface temperature, sea ice, and night marine air temperature since the late nineteenth century},
  journal = {Journal of Geophysical Research: Atmospheres},
  volume  = {108},
  year    = {2003},
  doi     = {10.1029/2002JD002670}
}

@article{lavergne2019,
  author  = {Lavergne, Thomas and Sørensen, Atle Macdonald and Kern, Stefan and Tonboe, Rasmus and Notz, Dirk and Aaboe, Signe and Bell, Louisa and Dybkjær, Gorm and Eastwood, Steinar and Gabarro, Carolina and Heygster, Georg and Killie, Mari Anne and Brandt Kreiner, Matilde and Lavelle, John and Saldo, Roberto and Sandven, Stein and Pedersen, Leif Toudal},
  title   = {Version 2 of the EUMETSAT OSI SAF and ESA CCI sea-ice concentration climate data records},
  journal = {The Cryosphere},
  volume  = {13},
  pages   = {49--78},
  year    = {2019},
  doi     = {10.5194/tc-13-49-2019}
}

@article{zhang2003piomas,
  author  = {Zhang, Jinlun and Rothrock, D. A.},
  title   = {Modeling Global Sea Ice with a Thickness and Enthalpy Distribution Model in Generalized Curvilinear Coordinates},
  journal = {Monthly Weather Review},
  volume  = {131},
  pages   = {845--861},
  year    = {2003},
  doi     = {10.1175/1520-0493(2003)131<0845:MGSIWA>2.0.CO;2}
}

@article{rohde2020,
  author  = {Rohde, Robert A. and Hausfather, Zeke},
  title   = {The Berkeley Earth Land/Ocean Temperature Record},
  journal = {Earth System Science Data},
  volume  = {12},
  pages   = {3469--3479},
  year    = {2020},
  doi     = {10.5194/essd-12-3469-2020}
}

@article{knutti2017,
  author  = {Knutti, Reto and Sedláček, Jan and Sanderson, Benjamin M. and Lorenz, Ruth and Fischer, Erich M. and Eyring, Veronika},
  title   = {A climate model projection weighting scheme accounting for performance and interdependence},
  journal = {Geophysical Research Letters},
  volume  = {44},
  pages   = {1909--1918},
  year    = {2017},
  doi     = {10.1002/2016GL072012}
}

@article{eyring2019,
  author  = {Eyring, Veronika and Cox, Peter M. and Flato, Gregory M. and Gleckler, Peter J. and Abramowitz, Gab and Caldwell, Peter and Collins, William D. and Gier, Bettina K. and Hall, Alex D. and Hoffman, Forrest M. and Hurtt, George C. and Jahn, Alexandra and Jones, Chris D. and Klein, Stephen A. and Krasting, John P. and Kwiatkowski, Lester and Lorenz, Ruth and Maloney, Eric and Meehl, Gerald A. and Pendergrass, Angeline G. and Pincus, Robert and Ruane, Alex C. and Russell, Joellen L. and Sanderson, Benjamin M. and Santer, Benjamin D. and Sherwood, Steven C. and Simpson, Isla R. and Stouffer, Ronald J. and Williamson, Mark S.},
  title   = {Taking climate model evaluation to the next level},
  journal = {Nature Climate Change},
  volume  = {9},
  pages   = {102--110},
  year    = {2019},
  doi     = {10.1038/s41558-018-0355-y}
}

@misc{gemini2025,
  author        = {{Gemini Team, Google}},
  title         = {Gemini 2.5: Pushing the Frontier with Advanced Reasoning,
                   Multimodality, Long Context, and Next Generation Agentic
                   Capabilities},
  year          = {2025},
  eprint        = {2507.06261},
  archivePrefix = {arXiv},
  primaryClass  = {cs.CL},
  doi           = {10.48550/arXiv.2507.06261},
  url           = {https://arxiv.org/abs/2507.06261},
  note          = {arXiv preprint, version 1, 7 July 2025}
}

@article{allen2021raincloud,
author = {Allen, Micah and Poggiali, Davide and Whitaker, Kirstie and Marshall, Tom and Langen, Jordy and Kievit, Rogier},
year = {2021},
month = {01},
pages = {63},
title = {Raincloud plots: a multi-platform tool for robust data visualization},
volume = {4},
journal = {Wellcome Open Research},
doi = {10.12688/wellcomeopenres.15191.2}
}

@misc{koldunov2026nereus,
  author       = {Koldunov, Nikolay},
  title        = {nereus: fast visualization and diagnostics for unstructured
                  climate model data},
  year         = {2026},
  howpublished = {\url{https://github.com/koldunovn/nereus}},
  note         = {Python package, version 0.4.1 and development version
                  (commit [hash]); MIT licence}
}

@article{brunner2026three,
  author  = {Brunner, Lukas and Ghosh, Rohit and Haimberger, Leopold and
             Hohenegger, Cathy and Putrasahan, Dian and Rackow, Thomas and
             Knutti, Reto and Voigt, Aiko},
  title   = {Three decades of simulating global temperature patterns with
             coupled global climate models},
  journal = {Communications Earth \& Environment},
  volume  = {7},
  pages   = {400},
  year    = {2026},
  doi     = {10.1038/s43247-026-03497-w}
}

@article{zumwald2020,
  author  = {Zumwald, Marius and Kn{\"u}sel, Benedikt and Baumberger, Christoph
             and Hirsch Hadorn, Gertrude and Bresch, David N. and Knutti, Reto},
  title   = {Understanding and assessing uncertainty of observational climate
             datasets for model evaluation using ensembles},
  journal = {WIREs Climate Change},
  volume  = {11},
  number  = {5},
  pages   = {e654},
  year    = {2020},
  doi     = {10.1002/wcc.654}
}

@misc{moreau2013prov,
  author       = {Moreau, Luc and Missier, Paolo},
  title        = {{PROV-DM}: The {PROV} Data Model},
  howpublished = {W3C Recommendation, World Wide Web Consortium},
  year         = {2013},
  month        = apr,
  url          = {https://www.w3.org/TR/2013/REC-prov-dm-20130430/},
  note         = {Editors. Accessed 14 December 2026}
}

@article{bretherton1999,
  author  = {Bretherton, Christopher S. and Widmann, Martin and Dymnikov,
             Valentin P. and Wallace, John M. and Blad{\'e}, Ileana},
  title   = {The effective number of spatial degrees of freedom of a
             time-varying field},
  journal = {Journal of Climate},
  volume  = {12},
  pages   = {1990--2009},
  year    = {1999},
  doi     = {10.1175/1520-0442(1999)012<1990:TENOSD>2.0.CO;2}
}

@unpublished{ghosh_eerie_inprep,
  author = {Ghosh, Rohit and Goldsworth, F. W. and others},
  title  = {When kilometre-scale meets centennial-scale: new science and
            lessons from {EERIE}},
  note   = {In preparation (provisional title)},
  year   = {2026}
}

@unpublished{ortega2026ifsnemo,
  author = {Ortega, Pablo and {Rocha Monteiro}, Nuno and Batlle Mart{\'\i}n, Marc
            and Keller, Kai and Hall, Harry and Acosta, Mario and
            Alerany Sol{\'e}, Marta and Arumi, Cristina and Axness, Marvin and
            Bretonni{\`e}re, Pierre-Antoine and Castrillo, Miguel and
            Correal, Victor and Dimdore-Miles, Oscar and Donat, Markus and
            Gaya-{\`A}vila, Aina and Ghosh, Supriyo and Gonz{\'a}lez, Iker and
            Hearne, Shane and Kuznetsova, Daria and Lapin, Vladimir and
            {De Luca}, Paolo and Maraldi, Bernardo and
            Martin-Martinez, Eneko and Paronuzzi, Stella and Pe{\~n}a, Carlos
            and S{\'a}nchez-Lorente, {\'A}ngel and Saurral, Ramiro I. and
            {van Thielen}, Ginka and Tourigny, Etienne and You, Cheng and
            Wagner, Ingo and Doblas-Reyes, Francisco Javier and
            Aengenheyster, Matthias and Anton, Lucian and Caprioli, Silvia and
            Davini, Paolo and {von Hardenberg}, Jost and Milinski, Sebastian
            and Murray-Watson, Rebecca and Nurisso, Matteo and
            Pedruzo-Bagazgoitia, Xabier and Pelletier, Charles and
            Rackow, Thomas},
  title  = {A hierarchy of high-resolution {IFS-NEMO} configurations for
            assessing recent and future climate},
  note   = {Submitted to Geoscientific Model Development},
  year   = {2026}
}

@misc{ghosh2025eeriefesom,
  author       = {Ghosh, Rohit and Cheedela, Suvarchal Kumar and
                  Wickramage, Chathurika and Wachsmann, Fabian and
                  Beyer, Sebastian and Aengenheyster, Matthias and
                  Becker, Tobias and Rackow, Thomas and Koldunov, Nikolay and
                  Sidorenko, Dmitry and Jung, Thomas},
  title        = {{EERIE}: Ocean Eddy-rich Kilometer-scale Climate Simulation
                  with Integrated Forecasting System ({IFS}) -- Finite volumE
                  Sea Ice-Ocean Model ({FESOM2.5}): historical simulation
                  (Version 1)},
  howpublished = {World Data Center for Climate (WDCC) at DKRZ},
  year         = {2025},
  doi          = {10.26050/WDCC/EERIE_FESOM_hist_v1}
}

@misc{monteiro2026eerienemo,
  author       = {Monteiro, Nuno Rocha and Ferrando, M. A. and Kuznetsova, Daria
                  and Bretonni{\`e}re, Pierre-Antoine and Martin, M. B. and
                  Keller, Kai and Ortega, Pablo and Wickramage, Chathurika},
  title        = {{EERIE}: Ocean Eddy-rich Kilometer-scale Climate Simulation
                  with {IFS-NEMO} (v4.0.7): Historical Simulation (Version 1)},
  howpublished = {World Data Center for Climate (WDCC) at DKRZ},
  year         = {2026},
  doi          = {10.26050/WDCC/EERIE_NEMO_hist_v1}
}

@misc{kroeger2026eerieicon,
  author       = {Kr{\"o}ger, J{\"u}rgen and Wickramage, Chathurika and
                  Wachsmann, Fabian},
  title        = {{EERIE}: Ocean Eddy-rich Kilometer-scale Climate Simulation
                  with {ICON}: Historical Simulation (Version 1)},
  howpublished = {World Data Center for Climate (WDCC) at DKRZ},
  year         = {2026},
  doi          = {10.26050/WDCC/EERIE_ICON_hist_v1}
}

@misc{remedio2026featherwebsite,
  author       = {Remedio, Armelle Reca and Pantiukhin, Dmitrii and
                  Kuznetsov, Ivan and Rajput, Maqsood Mubarak and
                  Beyer, Sebastian and Cheedela, Suvarchal K. and
                  Ghosh, Rohit and Jung, Thomas and Koldunov, Nikolay V.},
  title        = {Feather evaluation website: {EERIE} ten-member historical
                  simulations vs observations and {CMIP6} (1980--2014)},
  howpublished = {Zenodo},
  year         = {2026},
  version      = {v1},
  doi          = {10.5281/zenodo.25054711}
}

@article{hohenegger2023sapphire,
  author  = {Hohenegger, Cathy and Korn, Peter and Linardakis, Leonidas and
             Redler, Ren{\'e} and Schnur, Reiner and Adamidis, Panagiotis and
             Bao, Jiawei and Bastin, Swantje and Behravesh, Milad and
             Bergemann, Martin and Biercamp, Joachim and Bockelmann, Hendryk
             and Brokopf, Renate and Br{\"u}ggemann, Nils and Casaroli, Lucas
             and Chegini, Fatemeh and Datseris, George and Esch, Monika and
             George, Geet and Giorgetta, Marco and Gutjahr, Oliver and
             Haak, Helmuth and Hanke, Moritz and Ilyina, Tatiana and
             Jahns, Thomas and Jungclaus, Johann and Kern, Marcel and
             Klocke, Daniel and Kluft, Lukas and K{\"o}lling, Tobias and
             Kornblueh, Luis and Kosukhin, Sergey and Kroll, Clarissa and
             Lee, Junhong and Mauritsen, Thorsten and Mehlmann, Carolin and
             Mieslinger, Theresa and Naumann, Ann Kristin and Paccini, Laura
             and Peinado, Angel and Praturi, Divya Sri and Putrasahan, Dian and
             Rast, Sebastian and Riddick, Thomas and Roeber, Niklas and
             Schmidt, Hauke and Schulzweida, Uwe and Sch{\"u}tte, Florian and
             Segura, Hans and Shevchenko, Radomyra and Singh, Vikram and
             Specht, Mia and Stephan, Claudia Christine and
             {von Storch}, Jin-Song and Vogel, Raphaela and Wengel, Christian
             and Winkler, Marius and Ziemen, Florian and Marotzke, Jochem and
             Stevens, Bjorn},
  title   = {{ICON-Sapphire}: simulating the components of the {E}arth system
             and their interactions at kilometer and subkilometer scales},
  journal = {Geoscientific Model Development},
  volume  = {16},
  number  = {2},
  pages   = {779--811},
  year    = {2023},
  doi     = {10.5194/gmd-16-779-2023}
}

@inproceedings{zhong2020logical,
  author    = {Zhong, Wanjun and Tang, Duyu and Feng, Zhangyin and Duan, Nan and
               Zhou, Ming and Gong, Ming and Shou, Linjun and Jiang, Daxin and
               Wang, Jiahai and Yin, Jian},
  title     = {{LogicalFactChecker}: Leveraging Logical Operations for Fact
               Checking with Graph Module Network},
  booktitle = {Proceedings of the 58th Annual Meeting of the Association for
               Computational Linguistics},
  pages     = {6053--6065},
  year      = {2020},
  publisher = {Association for Computational Linguistics},
  doi       = {10.18653/v1/2020.acl-main.539}
}

@inproceedings{min2023factscore,
  author    = {Min, Sewon and Krishna, Kalpesh and Lyu, Xinxi and Lewis, Mike and
               Yih, Wen-tau and Koh, Pang and Iyyer, Mohit and
               Zettlemoyer, Luke and Hajishirzi, Hannaneh},
  title     = {{FActScore}: Fine-grained Atomic Evaluation of Factual Precision
               in Long Form Text Generation},
  booktitle = {Proceedings of the 2023 Conference on Empirical Methods in
               Natural Language Processing},
  pages     = {12076--12100},
  year      = {2023},
  publisher = {Association for Computational Linguistics},
  doi       = {10.18653/v1/2023.emnlp-main.741}
}

@inproceedings{dhuliawala2024cove,
  author    = {Dhuliawala, Shehzaad and Komeili, Mojtaba and Xu, Jing and
               Raileanu, Roberta and Li, Xian and Celikyilmaz, Asli and
               Weston, Jason},
  title     = {Chain-of-Verification Reduces Hallucination in Large Language
               Models},
  booktitle = {Findings of the Association for Computational Linguistics:
               ACL 2024},
  pages     = {3563--3578},
  year      = {2024},
  publisher = {Association for Computational Linguistics},
  doi       = {10.18653/v1/2024.findings-acl.212}
}

@inproceedings{manakul2023selfcheckgpt,
  author    = {Manakul, Potsawee and Liusie, Adian and Gales, Mark},
  title     = {{SelfCheckGPT}: Zero-Resource Black-Box Hallucination Detection
               for Generative Large Language Models},
  booktitle = {Proceedings of the 2023 Conference on Empirical Methods in
               Natural Language Processing},
  pages     = {9004--9017},
  year      = {2023},
  publisher = {Association for Computational Linguistics},
  doi       = {10.18653/v1/2023.emnlp-main.557}
}

@article{koldunov2024local,
  author  = {Koldunov, Nikolay and Jung, Thomas},
  title   = {Local climate services for all, courtesy of large language models},
  journal = {Communications Earth \& Environment},
  volume  = {5},
  pages   = {13},
  year    = {2024},
  doi     = {10.1038/s43247-023-01199-1}
}

@article{kuznetsov2025climsight,
  author  = {Kuznetsov, Ivan and Jost, Antonia Anna and Pantiukhin, Dmitrii and
             Shapkin, Boris and Jung, Thomas and Koldunov, Nikolay},
  title   = {Transforming climate services with {LLMs} and multi-source data
             integration},
  journal = {npj Climate Action},
  volume  = {4},
  pages   = {97},
  year    = {2025},
  doi     = {10.1038/s44168-025-00300-y}
}

@article{vaghefi2023chatclimate,
  author  = {Vaghefi, Saeid Ashraf and Stammbach, Dominik and Muccione, Veruska
             and Bingler, Julia and Ni, Jingwei and Kraus, Mathias and
             Allen, Simon and Colesanti-Senni, Chiara and Wekhof, Tobias and
             Schimanski, Tobias and Gostlow, Glen and Yu, Tingyu and Wang, Qian
             and Webersinke, Nicolas and Huggel, Christian and Leippold, Markus},
  title   = {{ChatClimate}: Grounding conversational {AI} in climate science},
  journal = {Communications Earth \& Environment},
  volume  = {4},
  pages   = {480},
  year    = {2023},
  doi     = {10.1038/s43247-023-01084-x}
}

@article{leippold2025factcheck,
  author  = {Leippold, Markus and Vaghefi, Saeid Ashraf and Stammbach, Dominik
             and Muccione, Veruska and Bingler, Julia and Ni, Jingwei and
             Colesanti Senni, Chiara and Wekhof, Tobias and Schimanski, Tobias
             and Gostlow, Glen and Yu, Tingyu and Luterbacher, Juerg and
             Huggel, Christian},
  title   = {Automated fact-checking of climate claims with large language
             models},
  journal = {npj Climate Action},
  volume  = {4},
  pages   = {17},
  year    = {2025},
  doi     = {10.1038/s44168-025-00215-8}
}

@inproceedings{wang2024charxiv,
  title     = {{CharXiv}: Charting Gaps in Realistic Chart
               Understanding in Multimodal {LLMs}},
  author    = {Wang, Zirui and Xia, Mengzhou and He, Luxi and
               Chen, Howard and Liu, Yitao and Zhu, Richard and
               Liang, Kaiqu and Wu, Xindi and Liu, Haotian and
               Malladi, Sadhika and Chevalier, Alexis and
               Arora, Sanjeev and Chen, Danqi},
  booktitle = {Advances in Neural Information Processing Systems
               ({NeurIPS} 2024), Datasets and Benchmarks Track},
  volume    = {37},
  year      = {2024},
  eprint    = {2406.18521},
  archivePrefix = {arXiv},
  url       = {https://arxiv.org/abs/2406.18521}
}

@article{zhou2026silent,
  title     = {Can We Trust {LLMs} for Complex {E}arth System Model
               Analysis? {S}ilent Failure and Evidence from
               Module-Grounded Benchmarking},
  author    = {Zhou, Tian and Qian, Yun and Leung, L. Ruby},
  journal   = {EGUsphere [preprint]},
  year      = {2026},
  doi       = {10.5194/egusphere-2026-2237}
}

@misc{kuznetsov2026aware,
  title     = {From {FAIR} to {AWARE}: Data Readiness for Agentic
               {AI} in the {E}arth Sciences},
  author    = {Kuznetsov, Ivan and Pantiukhin, Dmitrii and
               H{\"a}nzelmann, Sonja and Wachsmann, Fabian and
               S{\o}lvsteen, Jonas and Wiesmann, Daniel and
               Jung, Thomas and Koldunov, Nikolay},
  year      = {2026},
  eprint    = {2611.25209},
  archivePrefix = {arXiv},
  primaryClass  = {physics.ao-ph},
  note      = {arXiv [preprint]},
  url       = {https://arxiv.org/abs/2611.25209}
}

@misc{nguyen2026terrabench,
  title     = {{TerraBench}: Can Agents Reason Over Heterogeneous
               {E}arth-System Data?},
  author    = {Nguyen, Dat Tien and Nguyen, Thao and
               Maani, Fadillah Adamsyah and Le, Huy M. and
               Sheikh, Muhammad Umer and Saeed, Numan and
               Khan, Muhammad Haris and Khan, Salman},
  year      = {2026},
  eprint    = {2606.13148},
  archivePrefix = {arXiv},
  note      = {arXiv [preprint]},
  url       = {https://arxiv.org/abs/2606.13148}
}

@unpublished{roberts_hierarchy_inprep,
  author = {Roberts, Malcolm J. and others},
  title  = {Description of a hierarchy of global coupled climate models
            including eddy-rich resolution using {CMIP6}-based simulation
            design},
  note   = {In preparation},
  year   = {2026}
}

@techreport{openai2025gpt52,
  author      = {{OpenAI}},
  title       = {Update to {GPT-5} System Card: {GPT-5.2}},
  institution = {OpenAI},
  year        = {2025},
  month       = dec,
  url         = {https://openai.com/index/gpt-5-system-card-update-gpt-5-2/},
  note        = {Model snapshot \texttt{gpt-5.2-2025-12-11}. Accessed 18 December 2026}
}

@book{trewartha1980introduction,
  author    = {Trewartha, Glenn T. and Horn, Lyle H.},
  title     = {An Introduction to Climate},
  edition   = {5th},
  series    = {McGraw-Hill Series in Geography},
  publisher = {McGraw-Hill},
  address   = {New York},
  year      = {1980},
  pages     = {416},
  isbn      = {0-07-065152-3}
}

@book{kish1965survey,
  author    = {Kish, Leslie},
  title     = {Survey Sampling},
  publisher = {John Wiley \& Sons},
  address   = {New York},
  year      = {1965}
}

@techreport{roberts2024eerie_phase1,
  author      = {Roberts, Malcolm John and Jung, Thomas and Ortega, Pablo and
                 Ghosh, Rohit and Wachsmann, Fabian and von Storch, Jin-Song and
                 Kroeger, Juergen and Aengenheyster, Matthias and
                 Roberts, Christopher},
  title       = {Phase 1 simulations, including {HighResMIP} and {CMIP6}
                 {PI}-control simulations},
  type        = {{EERIE} project deliverable},
  institution = {Zenodo},
  year        = {2024},
  month       = nov,
  version     = {v1},
  doi         = {10.5281/zenodo.14288726},
  url         = {https://zenodo.org/records/14288726}
}

@misc{cmems2024sealevel,
  author    = {{E.U. Copernicus Marine Service Information}},
  title     = {Global Ocean Gridded {L4} Sea Surface Heights and Derived
               Variables Reprocessed 1993 Ongoing
               ({SEALEVEL\_GLO\_PHY\_L4\_MY\_008\_047}), {DUACS} {DT2024}},
  publisher = {Copernicus Marine Service, Marine Data Store},
  year      = {2024},
  doi       = {10.48670/moi-00148},
  note      = {last access: <date you downloaded the AVISO files>}
}

@article{kocha2026dt2024,
  author  = {Kocha, C. and Li{\'e}vin, M. and Pageot, Y. and Rubin, C. and
             Quet, V. and Octau, F. and Pujol, M.-I. and Prandi, P. and
             Philipps, S. and Dibarboure, G. and Denis, I. and
             Nogueira Loddo, C. and Bignalet-Cazalet, F.},
  title   = {Three decades of sea level multi-mission satellite data
             reprocessed to improve mesoscale quality while ensuring
             climate scale consistency},
  journal = {Earth System Science Data Discussions},
  year    = {2026},
  doi     = {10.5194/essd-2025-604},
  note    = {preprint}
}

@article{rohde2026besthr,
  author  = {Rohde, R. A. and Calvert, B. and Hausfather, Z.},
  title   = {Berkeley Earth Surface Temperature -- High-Resolution ({BEST-HR}):
             a 0.25$^\circ$ Global Gridded Temperature Data Set for Climate
             Monitoring},
  journal = {Earth System Science Data Discussions},
  year    = {2026},
  doi     = {10.5194/essd-2026-412},
  note    = {preprint, in review}
}

@misc{berkeleyearth2026hrdata,
  author    = {{Berkeley Earth}},
  title     = {Berkeley Earth High Resolution Dataset -- April 2026},
  publisher = {Zenodo},
  year      = {2026},
  doi       = {10.5281/zenodo.20428381}
}

\end{document}